\documentclass{aa}  
\usepackage{ragged2e}
\usepackage{inconsolata}
\usepackage{float}
\usepackage{graphicx}
\usepackage{tablefootnote}
\usepackage{academicons}
\usepackage{tikz,xcolor}
\newcommand{\orcidauthorA}{0009-0009-8988-0537}
\newcommand{\orcidauthorB}{0000-0001-6264-140X}
\newcommand{\orcidauthorC}{0000-0003-0079-1239}
\newcommand{\orcidauthorD}{0000-0002-0273-218X}
\usepackage{orcidlink}
\hypersetup{
    colorlinks=true,
    citecolor=blue,
    linkcolor=blue,
    urlcolor=blue,
}
\usepackage{natbib}
\usepackage{txfonts}
\usepackage{comment}
\usepackage{hyperref}

\def\medd{$\dot{m}_{\rm Edd}$}

\def\swift{{\it Swift}}

\def\spin{$\alpha^{*}$}
\def\ltransf{$L_{\rm transf}/L_{\rm disc}$}
\def\fcol{$f_{\rm col}$}

\def\psilt{$\Psi_{\rm \lambda}(t)$}

\def\gammal{$\Gamma_{\rm \lambda}(\nu)$}

\begin{document} 

\title{X-ray disc reverberation modelling of the timing and spectral properties of NGC 4151}

\author{M. Papoutsis \inst{1,2}
\and
I. E. Papadakis\inst{3,2}
\and
S. H. Ezhikode\inst{4}
\and
E. Kammoun\inst{5}
\and 
C. Panagiotou\inst{6} 
\and
M. Dovčiak\inst{7}
}

\titlerunning{Spectral/timing analysis of NGC\,4151}
\authorrunning{M. Papoutsis et al.}

\institute{Department of Physics, University of Crete, 71003 Heraklion, Greece \email{mpapoutsis@physics.uoc.gr}
\and 
Institute of Astrophysics, FORTH, GR-71110 Heraklion, Greece
\and
Department of Physics and Institute of Theoretical and Computational Physics, University of Crete, 71003 Heraklion, Greece
\and
St. Francis de Sales College (Autonomous), Electronics City, Bengaluru - 560100, India
\and
Cahill Center for Astronomy and Astrophysics, California Institute of Technology, 1200 California Boulevard, Pasadena, CA 91125, USA
\and
MIT Kavli Institute for Astrophysics and Space Research, Massachusetts Institute of Technology, Cambridge, MA 02139, USA
\and
Astronomical Institute of the Academy of Sciences, Boční II 1401, CZ-14100 Prague, Czech Republic
}


   \date{Received XXXX; accepted YYYY}

\abstract
{Multiwavelength monitoring campaigns of active galactic nuclei (AGN) have revealed correlated variability across the X-ray, UV, and optical bands. Physical modelling of this variability can place constraints on the geometry and energetics of the accretion flow and the X-ray corona. One physical framework for obtaining such constraints is X-ray disc reverberation, in which the variable coronal X-rays are reprocessed by the accretion disc, leading to variable UV/optical emission.}
{NGC\,4151 has been the target of well-monitored reverberation campaigns and is the brightest AGN in X-rays, making it a well-suited source for testing the model. We apply the X-ray disc reverberation framework to multiwavelength observations to investigate whether it can simultaneously reproduce the spectral and timing properties of the source, as probed by its mean spectral energy distribution (SED), UV/optical power spectral densities (PSDs), and interband time lags.}
{We used multiwavelength data from the intensive 2016 \textit{Swift} monitoring campaign to construct the mean X-ray/UV/optical SED and derive UV/optical PSDs. We first estimated the contributions of the host galaxy and emission lines to the \swift/UVOT broadband filters. We then modelled the average SED using \texttt{KYNSED}, a physical model for X-ray illuminated accretion discs in the lamp-post geometry. The best-fit parameter space obtained from the SED analysis was subsequently used to model the UV/optical PSDs. Finally, we tested whether the observed interband time lags are consistent with the model predictions of the parameter space that reproduces both the SED and PSDs.}
{We find that X-ray illumination of a standard accretion disc can simultaneously explain the spectral and timing properties of NGC\,4151. We also show that including the contribution from the broad line region to the observed lags improves the agreement between the model predictions and the data.}
{}

\maketitle

\section{Introduction}

It is generally accepted that active galactic nuclei (AGN) are powered by the accretion of matter onto a supermassive black hole in the form of a geometrically thin and optically thick disc \citep{SS73, NT73}. Most of the disc emission emerges in the ultraviolet and optical bands, while the observed X-rays are thought to originate from inverse Compton scattering of disc photons by energetic electrons in a hot corona \citep[e.g.][]{Haardt91}. However, the exact geometry and nature of the X-ray corona remain unknown \citep[see e.g.][for a review]{Kara25}. A defining property of AGN is flux variability across all wavebands, with larger amplitudes and shorter characteristic timescales observed at shorter wavelengths \citep[see e.g.][]{PP25}. Studying this variability provides an important probe of the physical processes that occur in the innermost regions of the AGN. However, the physical mechanisms driving the variability are still poorly understood.

Over the past decade, a large number of extensive multiwavelength monitoring campaigns of nearby Seyfert galaxies have been carried out. Space missions such as the Neil Gehrels Swift Observatory (\swift), \textit{AstroSat, NICER} and \textit{Hubble Space Telescope} (HST), as well as ground-based telescopes, have enabled long-term, high-cadence observations that simultaneously probe the X-ray and UV bands \citep[see, e.g.,][and references therein]{Cackett21, PP25}. These campaigns have provided an unprecedented view of the variability across the optical, UV, and X-ray bands in nearby Seyferts, allowing a detailed investigation of the correlation between the emission at different energy bands.

An important outcome of these monitoring campaigns is the emerging complexity of the multiwavelength variability pattern in nearby Seyfert galaxies. In several sources, the correlation between X-ray and UV emission is found to be weaker than the tight correlation observed between the UV and optical bands \citep[see e.g. Fig.\,2 in][]{Edelson19}. This behaviour appears to challenge the scenario in which UV/optical variability is driven solely by X-ray illumination and reprocessing in the accretion disc. However, such interpretations do not consider the case of a dynamically evolving X-ray corona \citep{Panagiotou22b}. Indeed, when variability in corona properties is taken into account, the observed weak X-ray–UV correlations are found to be naturally reproduced within the X-ray reverberation model, as demonstrated for the extensively monitored Seyfert galaxy NGC\,5548 \citep{Kammoun24,Papoutsis26}.

Another result of these campaigns is that interband time delays increase with wavelength across the UV and optical bands, following the expected lag-wavelength relationship of a thin accretion disc ($\tau\propto\lambda^{4/3}$). However, the measured lags appeared to be larger than predicted by simplified reverberation models \citep[e.g.][]{Fausnaugh_2016, Edelson_2017}. Several explanations have been proposed for this apparent discrepancy. Additional reprocessing in more distant regions, such as the broad line region (BLR), could introduce longer time delays \citep{Korista19, Netzer22}. Similarly, reprocessing from winds can also increase the observed interband time delays \citep[e.g.][]{Hagen24}. 
Obscuration may also contribute to the observed lag behaviour, as suggested by \citet{Lewin25}. 

Nevertheless, detailed reverberation modelling of the disc response to X-ray illumination in the lamp-post geometry has been shown to be consistent with observed time delays in nearby Seyferts \citep[e.g.][]{Kammoun212,Kammoun23}. These results motivate the application of physical models to interpret broadband variability properties of AGN in a self-consistent manner. \citet{Panagiotou22a} showed that the UV/optical time delays and power spectral densities (PSDs) of NGC\,5548 are fully consistent with X-ray reprocessing from a standard accretion disc. Similarly, \citet{Kumari25} found that both broadband X-ray/UV spectra and the time lags in NGC\,6814 can be explained by X-ray illumination. In addition, \cite{polioudakis26} demonstrated that the broadband UV/optical and X-ray spectral energy distribution (SED), as well as the UV/optical PSDs and time lags of Fairall\,9, can all be reproduced within the same framework. Our work adopts a similar approach for NGC\,4151.

NGC\,4151 was one of the targets of high-cadence \swift\ monitoring, also revealing a complex variability behaviour in which the correlation between the X-ray and UV bands appears weaker than the correlation between the UV and optical bands \citep{Edelson19}. 
We have previously applied a physically motivated X-ray reverberation model to the high-cadence \textit{Swift} monitoring observations presented by \citet{Edelson19} in order to 
explain the observed variability amplitude and interband time delays in NGC\,4151 \citep[as well as in other nearby Seyferts,][]{Papoutsis24}. Here, we present a more detailed analysis of the same dataset. In particular, we show that both the mean broadband optical/UV/X-ray spectral energy distribution and the timing properties of NGC\,4151 (i.e. the power spectra and interband lags) can be explained within the disc-corona reprocessing scenario, providing tight constraints on the system's physical parameters.

The paper is organised as follows. In Sect.\,\ref{sec:data} we describe the data used in our analysis. In Sect.\,\ref{sec:sed} we present the modelling of the mean SED. In Sect.\,\ref{sec:psd}, we outline the calculation of the observed UV/optical and X-ray power spectra and the physical modelling within the X-ray reverberation model. In Sect.\,\ref{sec:timelags}, we present the modelling of the time lags. In Sect.\,\ref{sec:discussion}, we summarise and discuss our results.

\section{The data}
\label{sec:data}

\subsection{The UV/optical observations}

We use the \swift\ UV and optical light curves listed in Table 2 of \cite{Edelson19}. \swift\ monitored NGC\,4151 for approximately 70 days, from MJD 57438 to 57507, with a mean sampling cadence of $\sim$0.21 days. To create the average SED that we model in Sect.\,\ref{sec:sed}, we compute the mean flux over the full duration of the light curves in the W2, M2, W1, U, B, and V bands and the error on the mean flux (i.e. the standard deviation divided by the square root of the number of points in the light curves). 

A fraction of the observed UV/optical emission originates from the host galaxy. Since we are interested in modelling the emission of the accretion disc, it is necessary to estimate the host galaxy emission flux and remove it from our SED. 
To do this, we perform a radial profile analysis of NGC\,4151, as described in Appendix\,\ref{app:host}. We find that the inferred host galaxy flux in the W2 and W1 bands deviates significantly from the overall shape of the host galaxy flux in all the other bands and from expectations based on galaxy templates (see Fig.\,\ref{fig:host}). Consequently, we excluded these bands from the SED analysis and kept only the M2 band to represent the UV portion of the spectrum.

Apart from host galaxy contamination, the \swift/UVOT filters also include contributions from variable emission lines. To understand the strength of this contribution, we perform a spectral decomposition of three HST/STIS observations, as explained in Appendix\,\ref{app:lines}. The analysis indicates that emission lines can contribute from $\lesssim 1$ to $16\%$ of the total observed flux depending on the filter. Because the line emission is variable, it is not possible to directly subtract this contribution from the UVOT measurements. Instead, to account for this uncertainty, but also for uncertainties associated with our host galaxy flux estimates, we added in quadrature an error of 5\% to the host-subtracted fluxes in all UV/optical bands.

\begin{figure*}[]
    \sidecaption
    \includegraphics[width=0.65\linewidth]{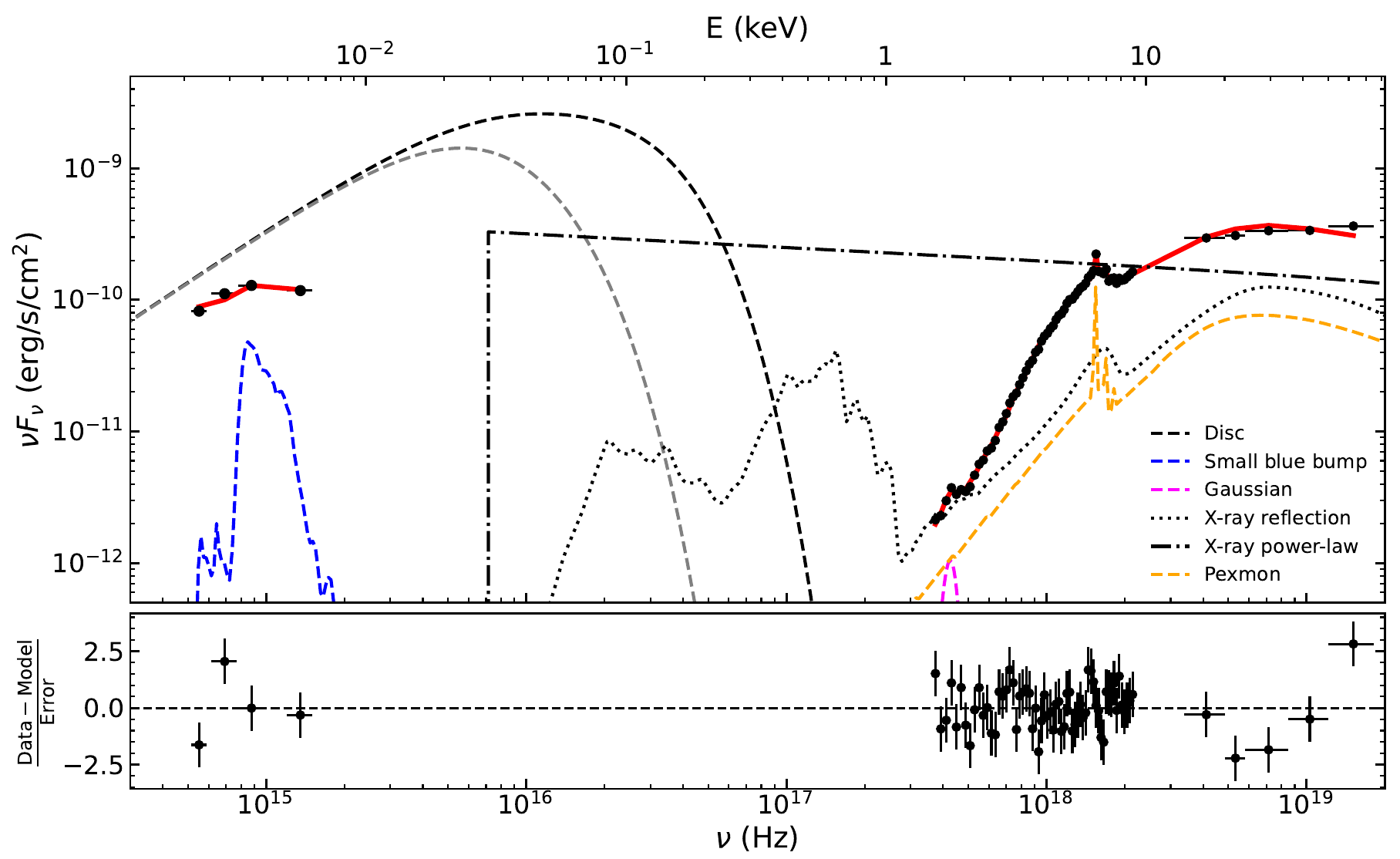}
    \caption{The average optical/UV/X-ray SED using the monitoring observations of \cite{Edelson19}. The black points show the data, and the solid red line shows the best-fit model for \ltransf<0 and \fcol=1.7 (see Sect.\,\ref{sec:sed} for details). We also show the unabsorbed emission of the different spectral components of the model: Balmer/Fe\,II template (blue dashed line), accretion disc (black dashed line), X-ray reflection (black dotted line), X-ray cutoff power-law (black dash-dot line), Gaussian emission line (pink dashed line), and reflection from distant, neutral material (orange dashed line). The grey dashed line shows the disc emission when \ltransf>0. The bottom panel shows the best-fit residuals.}
    \label{fig:mean_sed}
\end{figure*}

\subsection{The X-ray observations}

For the X-ray portion of the average SED, we extracted the mean X-ray spectrum using the \swift/XRT automatic data product generator\footnote{\url{https://www.swift.ac.uk/user_objects/}}  \citep{Evans09}. We considered all observations during the monitoring campaign. We binned the output spectrum using the optimal binning method of \cite{Kaastra16}. It is well known that AGN show flux-related spectral variations in the X-ray band \citep[see e.g.][]{sobolpapa09}. In this case, the mean of energy spectra with a power-law-like shape and variable spectral slopes does not exactly result in a spectrum with a pure power-law shape. For that reason, we assume a systematic uncertainty of 2\% on the averaged X-ray spectrum when fitting the data.

We focus on the 1.5--8 keV part of the spectrum because we are interested in modelling the nuclear emission of the source. At energies below 1.5 keV, the X-ray spectrum of NGC\,4151 is affected by neutral and warm absorption \citep[e.g.][]{Keck15} and, as a result, the nuclear emission at low energies is heavily obscured. The observed spectrum at these energies includes emission that is likely associated with a photoionised plasma located away from the nuclear source \citep[e.g.][]{Gianolli24}. Modelling this soft X-ray component is beyond the scope of this work. 

NGC\,4151 is sufficiently bright to be monitored at hard X-ray energies with the \swift/BAT instrument. We used the \texttt{BatAnalysis} Python package\footnote{\url{https://github.com/parsotat/BatAnalysis}}
\citep{Parsotan23, Parsotan25} to construct the time-averaged BAT spectrum of the source during the monitoring campaign. The \texttt{BatAnalysis} pipeline can be used to combine BAT survey data into mosaicked sky images for a given time bin and extract the spectrum for the source of interest.
We used the first five spectral bins of the output spectrum, covering the 14–75 keV energy range, and we adopted a systematic uncertainty of 5\% on the BAT spectral measurements, for reasons explained in Appendix\,\ref{app:bat}.

\section{The average broadband SED}
\label{sec:sed} 

The black points in Fig.\,\ref{fig:mean_sed} show the average broadband SED of NGC\,4151 derived as explained in the previous section. We fit the SED in \texttt{XSPEC} \citep{Arnaud96} using the model: 
\begin{multline}
    \textrm{Model} = \texttt{redden} \times \texttt{zredden} \times (\texttt{KYNSED}_{\texttt{UV/opt.}} + \texttt{sbb})\, + \\ \texttt{TBabs} \times [ \texttt{gauss}_{\texttt{1.75keV}} + \texttt{zTBabs} \times \texttt{zxipcf} \\\times (\texttt{KYNSED}_{\texttt{X-rays}} +  \texttt{gauss}_{\texttt{6.99keV}} + \texttt{pexmon})].
    \label{eq:xspec}
\end{multline}

\texttt{KYNSED}\footnote{\url{https://projects.asu.cas.cz/dovciak/kynsed}} \citep{Dovciak22} is a model that computes the emission from an accretion disc that is illuminated by an X-ray corona located above the central black hole (known as the lamp-post geometry). The corona is assumed to emit isotropically in its rest frame, with a continuum spectrum described by a power law with a high-energy exponential cutoff. Approximately half of the emitted X-rays intercept the accretion disc, where they are either reflected or absorbed. \texttt{KYNSED} self-consistently computes the thermal disc emission, including the contribution of the absorbed X-ray power, together with the X-ray reflection component \citep[calculated from the \texttt{xillver} tables;][]{García_2013, garcia_16}. Importantly, it takes into account all relativistic effects along the light path (from the corona to the disc, from the disc to the observer, and from the corona to the observer). We assume that the accretion disc extends from the innermost stable circular orbit to an outer radius of $10^{4} R_g$ ($R_g=GM/c^2$ is the gravitational radius of a black hole with mass $M$).

The spectral component \texttt{redden}, with $E(B-V)=0.0237$ \citep{Schlafly_2011}, accounts for the 
Galactic extinction in the UV/optical bands. The corresponding photoelectric absorption in the X-rays was modelled with \texttt{TBabs} using $N_{\rm H}=2.1\times10^{20}\ \mathrm{cm^{-2}}$  \citep{HI4PI}. To account for absorption from the host galaxy, we include the \texttt{zredden} component with $z=0.0033$ (taken from the NASA/IPAC Extragalactic database\footnote{\url{https://ned.ipac.caltech.edu/}}) with free $E(B-V)_{\rm host}$. The corresponding absorption in X-rays is taken into account with the \texttt{zTBabs} model with a fixed column density of $N_{\mathrm{H,host}} = 8.3 \times 10^{21} E(B{-}V)_{\mathrm{host}}\,\, \mathrm{cm^{-2}}$ \citep{Liszt21}. We also included a warm absorber using \texttt{zxipcf} \citep{Reeves08} with free column density $N_{\rm wa}$, ionisation parameter $\rm log\xi$, and covering fraction $C$. We assume the element abundances from \cite{Wilms00}.

We include a Gaussian emission line fixed at 1.75 keV to account for line emission from the photoionised plasma that produces the soft excess \citep[see e.g. Fig.\,3 in][]{Gianolli24}. This line improves the fit by $\Delta \chi^2 = 23$ for one additional free parameter. In addition, we include a Gaussian absorption line with negative normalisation at 6.99 keV to model absorption by highly ionised iron. The presence of this feature has been confirmed in high-resolution \textit{XRISM}/Resolve spectra \citep{Xrism24, Xiang25}, motivating its inclusion despite the limited spectral resolution of \swift/XRT. This line improves the fit by $\Delta \chi^2 = 6$ for one additional free parameter. Although \textit{XRISM} reveals additional absorption lines, including them does not significantly improve the fit.

\renewcommand{\arraystretch}{1.7}
\begin{table}[]
\begin{center}
\caption{Best-fit parameters and $1\sigma$ uncertainties for the average SED.}
\label{table:sed_best_fits}
\begin{tabular}{lcc}
\hline
Parameter & \ltransf>0 & \ltransf<0   \\
\hline
\fcol    &  1.7 & 1.7 \\ 
$E(B-V)_{\rm host}$  &  $0.16^{+0.03}_{-0.08}$ & $0.16^{+0.03}_{-0.05}$\\
Spin (\spin)                 & $>0.6 (0.998)$  & $>0.3 (0.998)$\\
\medd\ & $0.05^{+0.05}_{-0.01}$ & $0.06^{+0.04}_{-0.02}$\\
\ltransf$^1$               & $>0.35 (0.9)$ & $-0.75^{+0.4}_{-0.25}$\\
Height ($R_g$)  & $23^{+23}_{-20}$ & $23^{+26}_{-20}$\\ 
$\Gamma$    & $2.1^{+0.1}_{-0.2}$  & $2.1^{+0.1}_{-0.2}$\\
$E_{\rm cut}$ (keV)    & $>160(1000)$ & $>160(1000)$\\
$N_{\rm sbb}$(mJy) & $<17.3 (5.1)$   & $<17.8(5.3)$ \\
$N_{\rm wa} (10^{22} \rm cm^{-2})$    & $21^{+0.8}_{-1.2}$   &$21^{+0.8}_{-1.2}$\\
$\rm log(\xi /  \rm erg\,cm\,s^{-1})$    & $1.30^{+0.17}_{-0.19}$ &$1.29^{+0.17}_{-0.2}$\\
$C$    & $0.992^{+0.002}_{-0.003}$ &$0.992^{+0.002}_{-0.004}$\\
$N_{\rm pexmon}^{2}$ & $0.1^{+0.1}_{-0.06}$ &$0.1^{+0.1}_{-0.06}$\\
\hline
$\chi^2$ (dof=57)       &         72.2   &72.3\\
\hline
\end{tabular}
\end{center}
\textbf{Notes.} $(^1)$ We did not consider values of \ltransf\ $>0.9$ or \ltransf\ $<-1$, $(^{2})$ in photons/keV/cm$^2$/s at 1 keV. For parameters with upper or lower limits, the best-fit value is reported in parentheses.
\end{table}
\renewcommand{\arraystretch}{1}

The \texttt{sbb} model component accounts for the ``small blue bump'' emission originating from the Balmer continuum and the blended Fe\,II line emission from the BLR. For this, we use the template in \citet{Mehdipour15}, with free normalisation, $N_{\rm sbb}$ (the normalisation in this case was chosen to be equal to the component flux at the central wavelength of the U band filter). Finally, for the X-ray spectrum, we also include a neutral reflection component to account for the iron line and Compton hump emission from distant matter, modelled with \texttt{pexmon} \citep{nandra07}. The photon index and the high-energy cutoff of this component are tied to the \texttt{KYNSED} values. We set the reflection scaling factor at $-1$, corresponding to an isotropic source above a slab of material, and leave the normalisation, $N_{\rm pexmon}$, free to vary.

The parameters of the \texttt{KYNSED} model are: the black hole (BH) mass $M$, the accretion rate \medd, the BH spin \spin, the disc inclination $\theta$, the colour-correction factor \fcol \footnote{The emission of each disc element in \texttt{KYNSED} is modelled as a colour-corrected blackbody with a spectral hardening factor \fcol\ to account for electron scattering and vertical structure effects of the disc atmosphere.}, the height of the corona $h$, the photon index of the corona emission $\Gamma$, the high-energy cutoff $E_{\rm cut}$, and the power of the X-ray corona \ltransf. The parameter \ltransf\ quantifies the power that is transferred to the corona, $L_{\rm transf}$, as a fraction of the total accretion power, $L_{\rm disc}$. When \ltransf\ is positive, then $L_{\rm transf}$ is extracted from the disc and transferred to the corona (by an unknown mechanism), while when it is negative, the corona is powered by an external source of power (not associated with the accretion process). 

We assume a BH mass of $M=2.3\times10^7M_\odot$. This is taken from the AGN Black Hole Mass Database \citep{Bentz15} assuming $\langle f \rangle =4.3$ \citep{Grier13}. We fixed the disc inclination to $\theta = 60^\circ$ \citep{Bentz_2022}, and also used the same value for \texttt{pexmon}. We adopt a source distance of $D=16$ Mpc \citep{Yuan20}. We fit the model assuming that the X-ray source is powered either by the disc (\ltransf>0) or externally (\ltransf<0). For each case, we fit for three different \fcol\ values: $-1$, 1 and 1.7, where $-1$ is the value that corresponds to the prescription of \cite{Done12}. We leave \medd, \spin, $h$, $\Gamma$, $E_{\rm cut}$, and \ltransf\ free to vary. The total number of free model parameters in each case is 14 (i.e. the 6 free \texttt{KYNSED} parameters, the 4 parameters of the neutral and ionised absorbers, $N_{\rm pexmon}$, $N_{\rm sbb}$, and the normalisation of the 2 Gaussian lines).

We find that the model fits the mean SED equally well both when the corona is powered by the accretion disc (\ltransf>0) and when it is powered by an external energy source (\ltransf<0). In both cases, it is the value \fcol = 1.7 that gives the best fit with $\chi^2\simeq72$ for 57 degrees of freedom ($p_{\rm null}=0.09$). The cases \fcol$= -1,1$ give slightly poorer fits with $\chi^2\simeq78$. We can quantify the relative likelihood of the different \fcol\ models using the evidence ratio: $\epsilon = e^{(-\Delta\chi^{2}/2)} \simeq 0.05$ \citep[see, e.g.,][]{Emmanoulopoulos16}. Although the \fcol$=-1$ and $1$ models are not formally ruled out (which would require $\epsilon < 0.01$), we do not consider them further in our analysis. However, we note that the best-fitting parameters obtained for the different \fcol\ cases are consistent within their errors. Figure\,\ref{fig:mean_sed} shows the best-fitting model with the solid red line, for the case where the corona is powered externally (\ltransf<0) and the colour correction factor is \fcol = 1.7. The various lines show the unabsorbed spectral components. 

Table\,\ref{table:sed_best_fits} summarises the best-fit parameters and their $1\sigma$ errors for the \ltransf>0 and \ltransf<0 models with \fcol=1.7. To estimate parameter uncertainties, we use the \texttt{steppar} command in \texttt{XSPEC} to evaluate the variation of $\chi^2$ as a function of each parameter of interest. The $1\sigma$ confidence intervals were determined as the parameter range that satisfies $\Delta\chi^2=\chi^2-\chi^2_{\rm min}< 15.9$ \citep[$1\sigma$ range for 14 parameters of interest, e.g.][]{Lampton_76}. We note that \texttt{KYNSED} also computes the radius of the X-ray corona, $R_{\rm c}$, by assuming that the photon number is conserved during Comptonisation \citep[see Sect.\,2.2 in][]{Dovciak22}. Although this estimate is approximate, it provides a useful check of the physical consistency of the model \citep{Dovciak22}. For example, a corona radius considerably larger than its height (by a factor of $\sim 2$ or more) would indicate that the lamp-post geometry is inconsistent with the observed SED. The corona radius is not a fit parameter; it is computed after the fit and can be obtained with the \texttt{XSPEC} command \texttt{xset}. For both \ltransf\ scenarios, we obtain $R_{\rm c} \sim 35\,R_g$. This value lies within the $1\sigma$ confidence interval of the best-fit corona height, so the corona radius and height are approximately consistent with each other, and the inferred geometry is physically viable.

The best-fit parameters are almost identical for the two scenarios of the X-ray energy source (\ltransf>0 and \ltransf<0). At first sight, this result appears unexpected, as the two scenarios predict different levels of disc emission. In the \ltransf>0 case, nearly all the energy of the disc is transferred to the X-ray source. However, a portion of this energy will return to the disc, become absorbed, and increase the emission of the disc. In contrast, in the case \ltransf<0, no energy is extracted from the disc; instead, additional energy is given to the disc in the form of X-ray irradiation. Consequently, the disc in the case where \ltransf<0  should be hotter and brighter than in the case \ltransf>0. However, despite these physical differences, both scenarios provide an equally good fit to the observational data within the $\sim 2200-5400$\AA\ wavelength range. This is because the excess disc luminosity when \ltransf<0 is emitted at high energies that are not constrained by the available data (and where photoelectric absorption by our Galaxy dominates). Indeed, Fig.\,\ref{fig:mean_sed} shows that the disc emission peaks between 0.01 and 0.1\,keV when \ltransf<0 (black dashed line), while it peaks at lower energies when \ltransf>0 (grey dashed line). 

Another interesting outcome of the physical modelling of the broadband SED is that the best-fit solution implies a strong X-ray-reflection component originating from the accretion disc. The black dotted line in Fig.\,\ref{fig:mean_sed} shows a relativistically broadened Fe K$\alpha$ line and a strong Compton reflection hump.  Reflection from the disc contributes 12\% of the total observed 1.5--10 keV flux  (the primary power-law continuum and the reflection from distant material contribute 80\% and 8\%, respectively). Because of this contribution of the reflection component, the observed spectrum can appear relatively flat, whereas the intrinsic corona emission itself is considerably steeper, with a photon index of $\Gamma \sim 2.1$, which is steeper than the values reported in previous studies of this source \citep[$\Gamma \sim 1.5-1.9$, e.g.][]{Wang10, Keck15, Beuchert17, Zoghbi19, Kumar24}. 

At high energies (20–50 keV), the model slightly overpredicts the strength of the observed Compton hump. A likely explanation is provided by recent high-resolution observations of NGC\,4151, which have shown that the narrow Fe K$\alpha$ line is composed of multiple components 
\citep[see][]{Xrism24}. In our modelling, the narrow iron line emission is accounted for solely by a distant neutral reflector using the \texttt{pexmon} model. This approach associates all narrow-line flux with Compton-thick material, which implies a strong Compton hump. However, part of the narrow iron-line emission may originate from Compton-thin matter in the BLR \citep[as also suggested by][]{Miller18, Szanecki21}, which can produce significant line emission without a comparably strong reflection continuum at higher energies if the matter in the BLR is ionised. As a result, modelling the entire narrow line with \texttt{pexmon} can artificially enhance the predicted Compton hump. Despite this limitation, the discrepancy between the model and the data remains modest.

\section{The power spectra}
\label{sec:psd} 

In this section, we examine whether the observed power spectra in the optical and UV bands can be reproduced by X-ray reverberation within the lamp-post geometry, adopting the same set of model parameters that successfully describe the average SED, and using the observed PSD in X-rays. We begin by explaining the calculation of the observed power spectra, followed by a description of the physical model and fitting to the data.

\subsection{Estimation of the observed power spectra}

We used the periodogram as the basis for the power spectral density estimation in all bands. The periodogram requires evenly sampled light curves. To create them, we first determine the mean sampling interval, $\Delta t$, for each light curve and then construct uniformly spaced light curves with cadence $\Delta t$ using linear interpolation of the original measurements. The median time difference between the original data points and the interpolated grid is $\sim 0.1$ days, which is shorter than the shortest timescale probed by the periodogram. Therefore, we do not expect the interpolation procedure to introduce spurious variability.

Recently, \citet{polioudakis26} computed the X-ray and UV/optical power spectra of Fairall\,9 using a method similar to the one adopted here, and tested the effect of the interpolation on the power spectrum estimation \citep[Appendix\,A in][]{polioudakis26}. In that work, we simulated light curves following the method of \citet{TK95}, resampled them using the observed sampling pattern, and computed the power spectrum after linear interpolation, exactly as done for the real data. We found that the input power spectrum is recovered well. We expect the PSD recovery to be at least as good for NGC\,4151, whose light curves are better sampled (i.e. relative to its own mean cadence, its gaps are both fewer and shorter than those of Fairall\,9). 

We calculate the periodogram in the optical and UV bands using the following equation:
\begin{equation}
    I_{\lambda}(\nu_j)=\frac{2\Delta t}{N} \left | \sum_{k=1}^{N}
    \left[f_{\lambda}(t_k) -\overline{f_{\lambda}}\right] \cdot e^{-2\pi i \nu_j t_k}\right |^2,
\label{eq:per}
\end{equation}
where $\lambda$ is the wavelength of each filter, $f_{\lambda}(t_k)$ is the point in the interpolated light curve at time $t_k$, $\overline{f_{\lambda}}$ is the mean and $N$ is the number of points in the light curve. The periodogram is evaluated at the Fourier frequencies $\nu_j = j/(N\Delta t)$ for $j = 1, 2, \dots, N/2$. The periodogram has units of (erg/s/cm$^2$/\AA)$^2$ $\times$ 1/day$^{-1}$ and is an estimator of the contribution of the sinusoids with frequency $\nu_j$ to the variance of the light curves. Its square root is proportional to the amplitude of the variability components of the SED at all sampled timescales, in physical units.

The periodogram values follow a $\chi^2$ distribution with two degrees of freedom, which is strongly asymmetric. Their variance is large and depends on the underlying (and unknown) intrinsic power spectrum of the process, which is the quantity we seek to estimate. To reduce scatter, it is customary to average adjacent periodogram values. When binning is performed in logarithmic space, approximately 20 points per bin are required for the distribution of the averaged log-periodogram to be approximately Gaussian \citep{Papadakis93}. In this case, the error of the binned log-periodogram estimates is known and is equal to $\sqrt{0.31/M}$, where $M$ is the number of log-periodogram estimates per bin. We note that when taking the logarithm of the periodogram, we add 0.25068 \citep{Vaughan05} to remove the bias \citep[as explained in][]{Papadakis93}.

\begin{figure}[]
    \centering
    \includegraphics[width=0.95\linewidth]{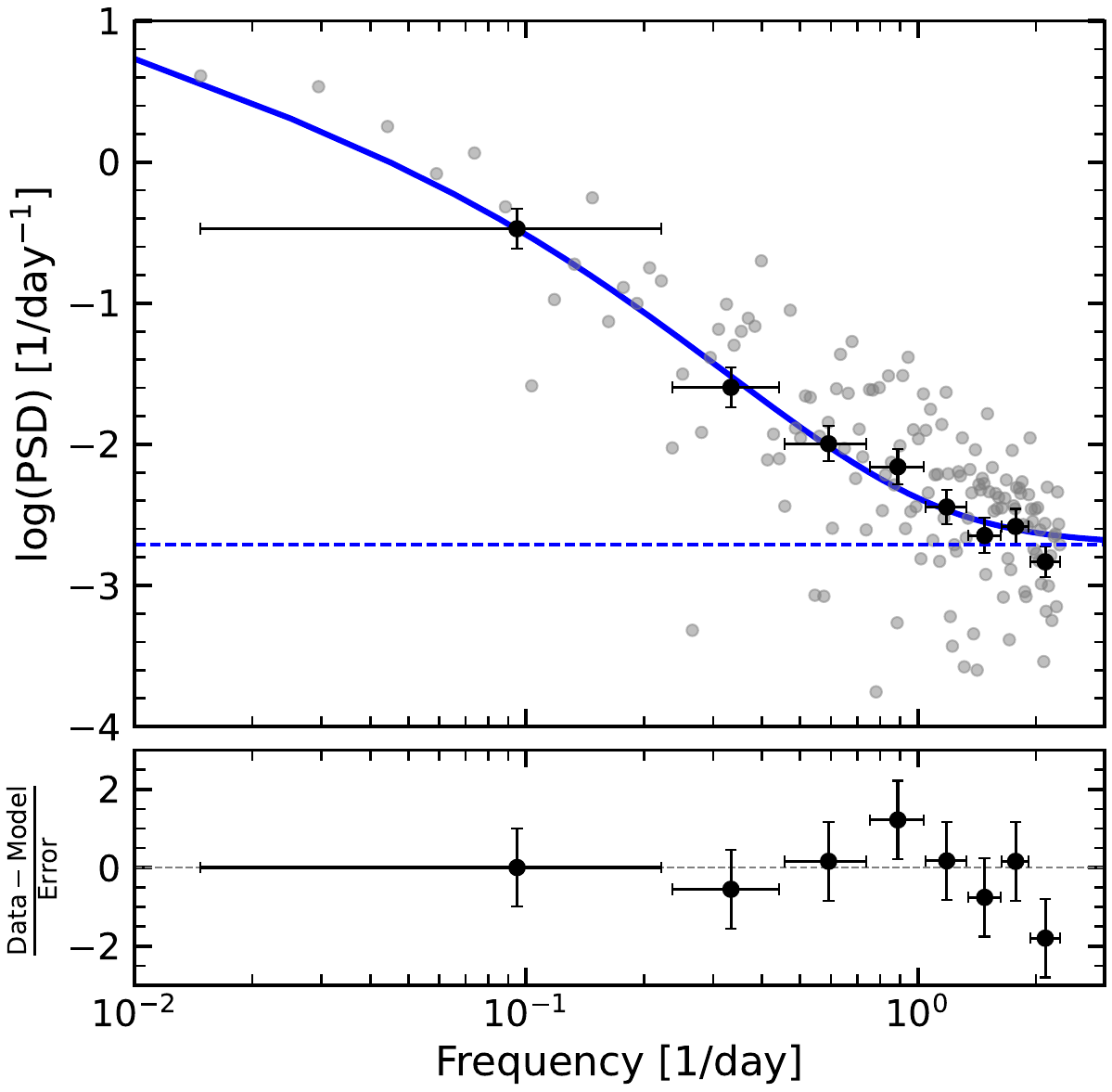}
    \caption{The X-ray power spectrum. The grey points show the X-ray log-periodogram, and the black points show the binned values. The blue line shows the best-fit bending power-law model. The blue dashed line shows the Poisson noise level. The bottom panel shows the best-fit residuals.}
    \label{fig:xray_psd}
\end{figure}

\subsection{The observed X-ray power spectrum}
\label{subsec:xray_psd}

To model the UV/optical power spectra under the assumption of X-ray reprocessing, we first need to compute the observed X-ray power spectrum. This is derived following the procedure we described above and using Eq.\,(\ref{eq:per}). The only difference is that the X-ray periodogram is normalised by the square of the mean count rate. With this normalisation, the X-ray power spectrum has units of 1/day$^{-1}$. We computed the X-ray periodogram in the 1.5--10 keV band using the ``HX'' light curve of \cite{Edelson19}. The resulting periodogram is transformed to logarithmic space and binned into groups of 20 consecutive points. For the first two frequency bins, we use 15 points per bin (instead of 20) in order to extend the low-frequency coverage of the PSD. Figure\,\ref{fig:xray_psd} shows the periodogram and the binned X-ray periodogram.

We model the X-ray PSD with a bending power-law of the form
\begin{equation}
    \label{bending power law}
    \log\left[ \rm PSD_X(\nu) \right] = \log\left[A\cdot \nu^{-1}\cdot \frac{1}{1+(\frac{\nu}{\nu_b})^{s-1}}
    +C_{\mathrm{PN, X}}\right].
\end{equation}
This function has a power-law-like shape with a slope of $-1$ at low frequencies that steepens to $-s$ above a characteristic bend frequency, $\nu_b$. It has been shown many times that this function fits well the X-ray power spectrum of Seyfert galaxies \citep[see e.g.][for a recent review]{PP25}. The term $C_{\mathrm{PN,X}}$ accounts for the contribution of Poisson noise to the power spectrum. For a periodogram normalised by the square of the mean count rate, $\overline{CR}$, it is given by $C_{\mathrm{PN, X}}=2\cdot \Delta t\cdot \overline{\sigma_{\mathrm{err}}^2}/\overline{CR}^2$, where $\overline{\sigma^2_{\rm err}}$ is the mean squared error of the light curve points. When fitting the X-ray PSD, we kept $C_{\rm PN,X}$ fixed at this value. 

Since the observed power spectrum does not extend to sufficiently low frequencies, the bend frequency cannot be constrained directly from the data. We therefore fix $\nu_b = 0.11$ day$^{-1}$, following \citet{Markowitz03} (see their Table\,5), and allow only the normalisation and the high-frequency slope to vary. We find that this model fits the data well with $\chi^2=6.3$ for 6 degrees of freedom. The best-fitting parameters are $A=0.057^{+0.030}_{-0.019}$ and $s=2.45^{+0.29}_{-0.26}$. The best-fitting model is shown with the blue line in Fig.\,\ref{fig:xray_psd}. The $1\sigma$ errors correspond to the parameter intervals that satisfy $\Delta\chi^2=(\chi^2-\chi^2_{\rm min})< 2.3$ \citep[$1\sigma$ range for 2 parameters of interest, e.g.][]{Lampton_76}.

In our reverberation modelling, we adopt this best-fitting model as the PSD of the coronal X-ray emission. We note, however, that this is an approximation, mainly for two reasons. First, the observed light curve includes contributions from the disc and distant reflection, which can dilute the measured variability amplitude if they vary less than the coronal continuum. This effect should be negligible for disc reflection, since disc reflection should respond to variable coronal emission on timescales shorter than the shortest timescale probed by the X-ray PSD ($\sim$0.5 days). The distant reflection, on the other hand, may vary less on the timescales probed here, but it contributes only $\sim$8\% of the 1.5--10\,keV flux (Sect.\,\ref{sec:sed}), so its effect on the PSD should be small. Second, if the complex absorption in NGC\,4151 is variable, it would add variability that is not intrinsic to the corona, and the observed X-ray PSD would then overestimate the intrinsic coronal variability responsible for driving the UV/optical variations. These two effects act in opposite directions and may partly cancel each other out, although their exact impact is difficult to quantify.

As a simple test of how significant these effects may be, we repeated the analysis after varying the PSD normalisation and slope around their best-fitting values. Specifically, we tested $(A, s) = (0.087, 2.45)$, $(0.038, 2.45)$, $(0.057, 2.74)$ and $(0.057, 2.19)$, that is, the upper and lower $1\sigma$ limits of each parameter with the other fixed at its best-fitting value, and found that the main results of this work are not significantly affected.

\begin{figure*}[]
    \centering
    \includegraphics[width=1\linewidth]{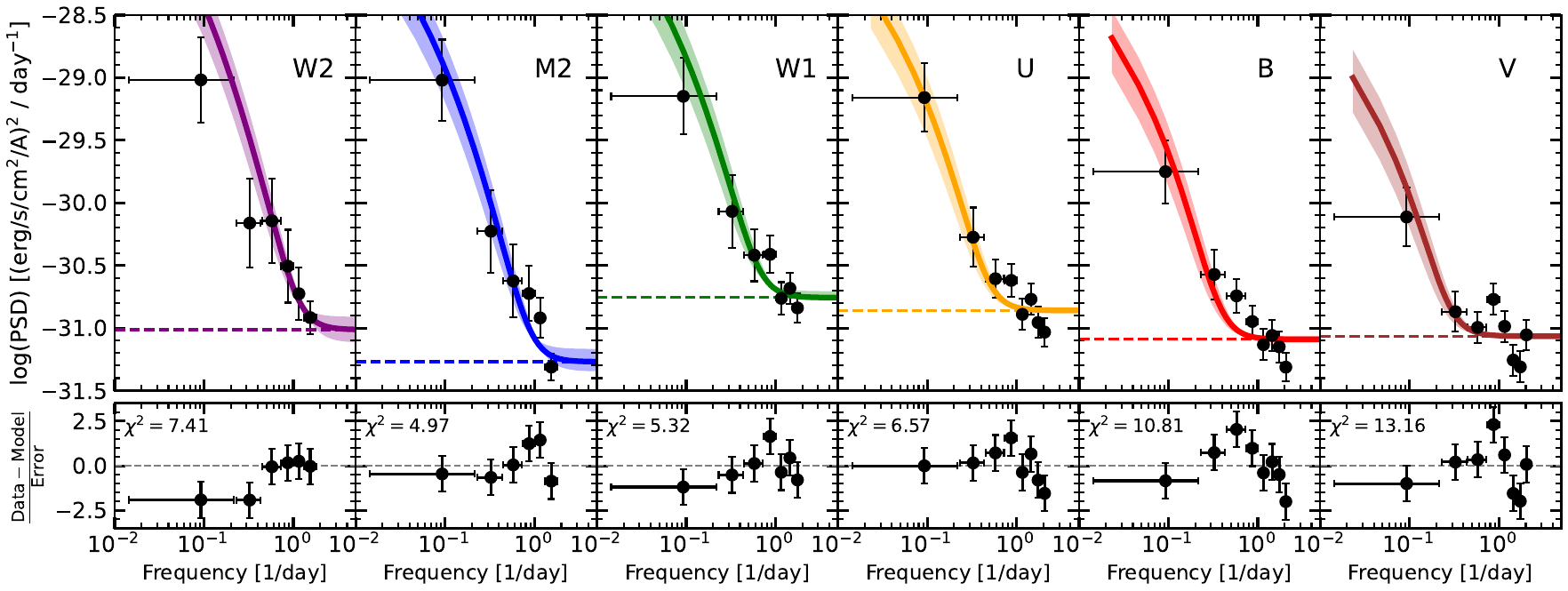}
    \caption{The black points show the observed UV/optical power spectra, and the solid lines show the best-fitting model within the common parameter space for the \ltransf<0 case. The shaded regions show the range of model power spectra across the common parameter space (see Sect.\,\ref{sec:psd_results}). The dashed horizontal lines indicate the best-fit Poisson-noise levels. The bottom panels show the residuals between the data and the best-fitting model. We note that the error bars of the power spectra show the total error, that is $\sqrt{\sigma_{\mathrm{obs},\lambda}^2 + \sigma_{\mathrm{mod},\lambda}^2}$ (see Sect.\,\ref{subsec:fitting} for more details).}
    \label{fig:uvopt_psd}
\end{figure*}

\subsection{The observed UV/optical power spectra}

We use Eq.\,(\ref{eq:per}) to compute the periodogram of the W2, M2, W1, U, B and V light curves of \citet{Edelson19}. We note that, although the W2 and W1 bands were excluded from the SED analysis because of uncertainties in the estimate of the flux of the host galaxy, they can still be used for the PSD analysis. This is because the flux of the host galaxy is constant and cancels out when we use the difference 
$(f_{\lambda}(t_k) -\overline{f_{\lambda}})$ in the estimation of the periodogram. 
We then computed the logarithm of the periodograms and binned them into groups of 20 consecutive points. As with the X-ray PSD, we used 15 points per bin for the first two frequency bins in order to extend the low-frequency coverage of the PSD. The points in Fig.\,\ref{fig:uvopt_psd} show the observed binned periodograms of the UV/optical bands. These power spectra probe the variability in NGC\,4151 over timescales ranging from approximately 10 to 0.5 days, with the lowest-frequency bin extending down to $\sim 1/70$ day$^{-1}$. 

\subsection{Physical modelling of the UV/optical power spectra}
\label{subsec:model}

In the case of X-ray illumination, a portion of the X-rays is absorbed in the disc and acts as an additional source of heating, increasing the disc temperature and thus its emission. If the X-rays are variable, then the UV/optical emission of the disc will be variable as well. In that case, the UV/optical power spectrum is given by \citep[e.g.][]{Papadakis16}: 
\begin{equation}
    \label{eq:modelpsd}
    \rm PSD_{\lambda}(\nu)=|\Gamma_{\lambda}(\nu)|^2 \cdot PSD_{X}(\nu),
\end{equation}
where $\rm PSD_{\lambda}(\nu)$ and $\rm PSD_X(\nu)$ represent the power spectrum at wavelength $\lambda$ and in X-rays, respectively. $\Gamma_{\lambda}(\nu)$ is the transfer function of the accretion disc. This function is equal to the Fourier transform of the disc response function, \psilt:
\begin{equation}
    \label{transfer fun}
    \Gamma_{\lambda}(\nu) = \int_{-\infty}^{+\infty} \Psi_{\lambda}(t)
    \cdot e^{-2\pi i \nu t} dt.
\end{equation}
The disc response function describes how the disc responds to the illumination of X-rays and depends on all the physical parameters of the accretion disc/X-ray source system \citep[see][for a more detailed description of this function]{Kammoun211, Kammoun23}.

Before we use Eq.\,(\ref{eq:modelpsd}) to model the observed power spectra, we need to account for absorption from our Galaxy and the host galaxy \citep[see][for a detailed explanation of this effect]{Panagiotou22a}. We also need to account for the Poisson noise in the UV/optical light curves, $C_{\rm PN, \lambda}$. This could be computed from the mean squared error of the light curve points, as we did for the X-ray PSD. However, the resulting noise level is higher than the high-frequency flattening seen in the observed power spectra.\footnote{For example, the Poisson noise we obtain for the V band from the light curve errors is $\log C_{\rm PN, V}=-30.69$, which is significantly higher than the level indicated by the flattening of the V-band PSD in the rightmost panel of Fig.\,\ref{fig:uvopt_psd}.} We therefore treat $C_{\rm PN, \lambda}$ as a free parameter, and compare its best-fit values with the noise levels computed from the light curve errors at the end of Sect.\,\ref{sec:psd_results}.

Taking these effects into account, our final model for the UV/optical power spectra can be written as:
\begin{equation}
    \rm \label{eq:modelpsd_final}
    PSD_{mod,\lambda}(\nu) = f_{\text{G}}^2  \cdot f_{\text{host}}^2  \cdot |\Gamma_{\lambda}(\nu)|^2 \cdot PSD_{X}(\nu) \cdot L_{\mathrm{X,Edd}}^2 + C_{PN,\lambda},
\end{equation}
where $f_{\text{G, host}}=10^{-A^{\rm G, host}_\lambda/2.5}$. The extinction at each wavelength, $A_\lambda$, was calculated using the equations in \cite{Cardelli89} with $R_V=3.1$ and $E(B-V)=0.0237$ for our Galaxy \citep{Schlafly_2011} and the best-fit values listed in Table\,\ref{table:sed_best_fits} for the host galaxy. The factor $L_{\mathrm{X,Edd}}$ is the total X-ray luminosity in Eddington units and accounts for the fact that the disc response functions are normalised to this luminosity \citep{Panagiotou22a, Papoutsis24, polioudakis26}.

\subsection{Fitting the UV/optical power spectra}
\label{subsec:fitting}

To use Eq.\,(\ref{eq:modelpsd_final}), we need to compute the disc transfer function, \gammal, which is derived from the disc response function, \psilt. We use the \texttt{KYNxiltr}\footnote{\url{https://projects.asu.cas.cz/dovciak/kynxiltr}} code to compute \psilt\ \citep{Kammoun23}. This code computes the response function of an accretion disc illuminated by X-rays in the lamp-post geometry, assuming the same physical set-up as \texttt{KYNSED}. Having the disc response function, we can calculate the disc transfer function as follows: 
\begin{equation}
    \label{eq:discrete_transfer}
    \Gamma_{\lambda}(\nu_j) = 
    \frac{\sum_{k=0}^{N_{r}-1} \Psi(t_k)\ e^{-2\pi i \nu_j t_k}\ \Delta t_r }
    {\Delta \lambda \cdot e^{i\pi \nu_j T_{\mathrm{flash}}}\cdot \mathrm{sinc}(\pi \nu_j 
    T_{\mathrm{flash}})},
\end{equation}
where $\nu_j = j/(N_r\cdot {\Delta t}_r)$, $j=1,2,...,N_r/2$ with $N_r$ the number of points in the response function and $\Delta t_r$ the time step between adjacent points. The transfer function is divided by the bandwidth, $\Delta \lambda$, in order to express the model power spectrum in the same units as the observed one (i.e. (erg/s/cm$^2$/\AA)$^2$ $\times$ 1/day$^{-1}$). The exponential and sinc factors in the denominator are necessary corrections to account for the finite temporal width, $T_{\mathrm{flash}}$, of the X-ray flash that illuminates the disc \citep{epitropakis16}. Finally, the transfer function in Eq.\,(\ref{eq:discrete_transfer}) is also divided by $D^2$, since the \texttt{KYNxiltr} response functions are computed assuming a distance of 1 Mpc. We note that $L_{\mathrm{X,Edd}}$ needed in Eq.\,(\ref{eq:modelpsd_final}) is also computed from \texttt{KYNxiltr}.

The model parameters of \texttt{KYNxiltr} are the same as those of \texttt{KYNSED}. A detailed discussion on how the disc transfer function depends on the various physical parameters can be found in \citet{Panagiotou22a} and \citet{Papoutsis25}. We aim to compute the model PSDs using the parameter combinations that provide good fits to the mean SED, to investigate whether X-ray reverberation can simultaneously reproduce the observed UV/optical PSDs of NGC\,4151.

We use Eq.\,(\ref{eq:modelpsd_final}) to compute model UV/optical power spectra for each band and for the full $1\sigma$ confidence ranges listed in Table\,\ref{table:sed_best_fits}. Specifically, we sample the $1\sigma$ intervals of \medd\ and \ltransf\ in steps of 0.004 and 0.05, respectively, and the $1\sigma$ interval of $h$ with 20 logarithmically spaced values, which gives a finer sampling at small heights. We fix the BH spin, the photon index and the high-energy cutoff to their best-fit values derived from the mean SED. We computed model PSDs for all combinations of the three free parameters \medd, $h$, and \ltransf\ within the ranges described above.\footnote{This results in a grid of 3840 models for the \ltransf>0 case and 4480 models for the \ltransf<0 case.}

To find which parameters can fit well the observed power spectra, we compute the following $\chi^2$ statistic:
\begin{equation}
    \label{chi2} \rm
    \chi^2 = \sum_{\lambda_j=1}^6 \sum_{i=1}^{N_{\lambda_j}} 
    \frac{ 
    \left( 
    \log[ \rm{PSD}_{ \rm obs,\lambda_{j}}(\nu_i)]-\log[{PSD} _{\rm mod,\lambda_j}(\nu_i)] 
    \right)^2
    }
    {\sigma_{\mathrm{obs},\lambda_j}^2(\nu_i) + \sigma_{\mathrm{mod},\lambda_j}^2(\nu_i)},
\end{equation}
where $\rm PSD_{ \rm obs,\lambda_{j}}$ and  $\rm PSD_{ \rm mod,\lambda_{j}}$ are the observed and model power spectra, respectively, $\rm N_{\lambda_j}$ is the number of points in $\rm PSD_{ \rm obs,\lambda_{j}}$, and  $\rm \sigma_{\mathrm{obs},\lambda_j}$, $\rm \sigma_{\mathrm{mod},\lambda_j}$ are the errors of the observed and model PSDs, respectively. The error $\rm \sigma_{\mathrm{mod},\lambda_j}$ arises from the uncertainties in the parameters of the X-ray PSD, namely its normalisation and high-frequency slope (as determined in Sect.\,\ref{subsec:xray_psd}), and the uncertainty of the host galaxy absorption $E(B-V)_{\rm host}$ (listed in Table\,\ref{table:sed_best_fits}). These parameters have asymmetric (upper and lower) error bars. We approximate these uncertainties as symmetric by taking their average and computing $\sigma_{\mathrm{mod},\lambda_j}$ from standard error propagation using Eq.\,(\ref{eq:modelpsd_final}). The free parameters of the PSD fitting we perform are 9: the 3 model parameters $h$, \ltransf, \medd, and the 6 noise constants $C_{\rm PN, \lambda_j}$. The observed power spectra have a total of 43 data points, resulting in 34 degrees of freedom (dof) for the fit. 

\subsection{Best-fit results}
\label{sec:psd_results}

The model fits the observed UV/optical power spectra well both in the case of an accretion-powered corona (\ltransf>0, $\chi^2=45.1$/34 dof, $p_{\rm null}\simeq 0.1$) and in the case of an externally powered corona (\ltransf<0, $\chi^2=46.0$/34 dof,
$p_{\rm null}\simeq 0.08$), when the model parameters are restricted to the $1\sigma$ confidence intervals of the SED fit. We identify the parameter combinations that reproduce the UV/optical PSDs within $1\sigma$ by requiring $\Delta\chi^2=\chi^2-\chi^2_{\rm min}< 10.4$ \citep[$1\sigma$ range for 9 parameters of interest, e.g.][]{Lampton_76}.

These fits, however, do not guarantee that the selected models also reproduce the SED. The $1\sigma$ intervals in Table\,\ref{table:sed_best_fits} are projections of a multi-dimensional confidence region onto the one-dimensional interval for each parameter separately. If \medd, \ltransf, and $h$ are correlated, a combination in which each parameter lies within its own $1\sigma$ interval does not necessarily lie within the joint confidence region of the SED fit. For this reason, our analysis includes a third step. After (i) computing model PSDs on a grid that covers the $1\sigma$ intervals of the SED fit and (ii) selecting the grid points that reproduce the PSDs within $1\sigma$, we (iii) re-fit the mean SED at each of these points, with \medd, \ltransf, and $h$ fixed and the remaining parameters free, and keep only the combinations that also satisfy the SED $1\sigma$ criterion ($\Delta\chi^2 < 15.9$; Sect.\,\ref{sec:sed}). In this way, we can identify the common parameter space that fits well both the power spectra and the SED.

\renewcommand{\arraystretch}{1.7}
\begin{table}[]
\begin{center}
\caption{Ranges of the parameters that reproduce both the average SED and the UV/optical power spectra within $1\sigma$, and $\chi^2$ of the best-fitting models within these ranges.}
\label{tab:common_parameters}
\begin{tabular}{lcc}
\hline
Parameter & \ltransf>0 & \ltransf<0 \\
\hline
\medd\              & $[0.06,\,0.10]$ & $[0.06,\,0.10]$ \\
\ltransf            & $[0.4,\,0.9]$   & $[-1.0,\,-0.4]$ \\
Height ($R_g$)      & $[3,\,6]$       & $[4,\,7]$ \\
\hline
$\chi^2_{\rm PSD}$ (dof=34) & 46.6 & 48.2 \\
$\chi^2_{\rm SED}$ (dof=60) & 79.5 & 80.7 \\
\hline
\end{tabular}
\end{center}
\end{table}
\renewcommand{\arraystretch}{1}

\begin{figure}[]
    \centering
    \includegraphics[width=1\linewidth]{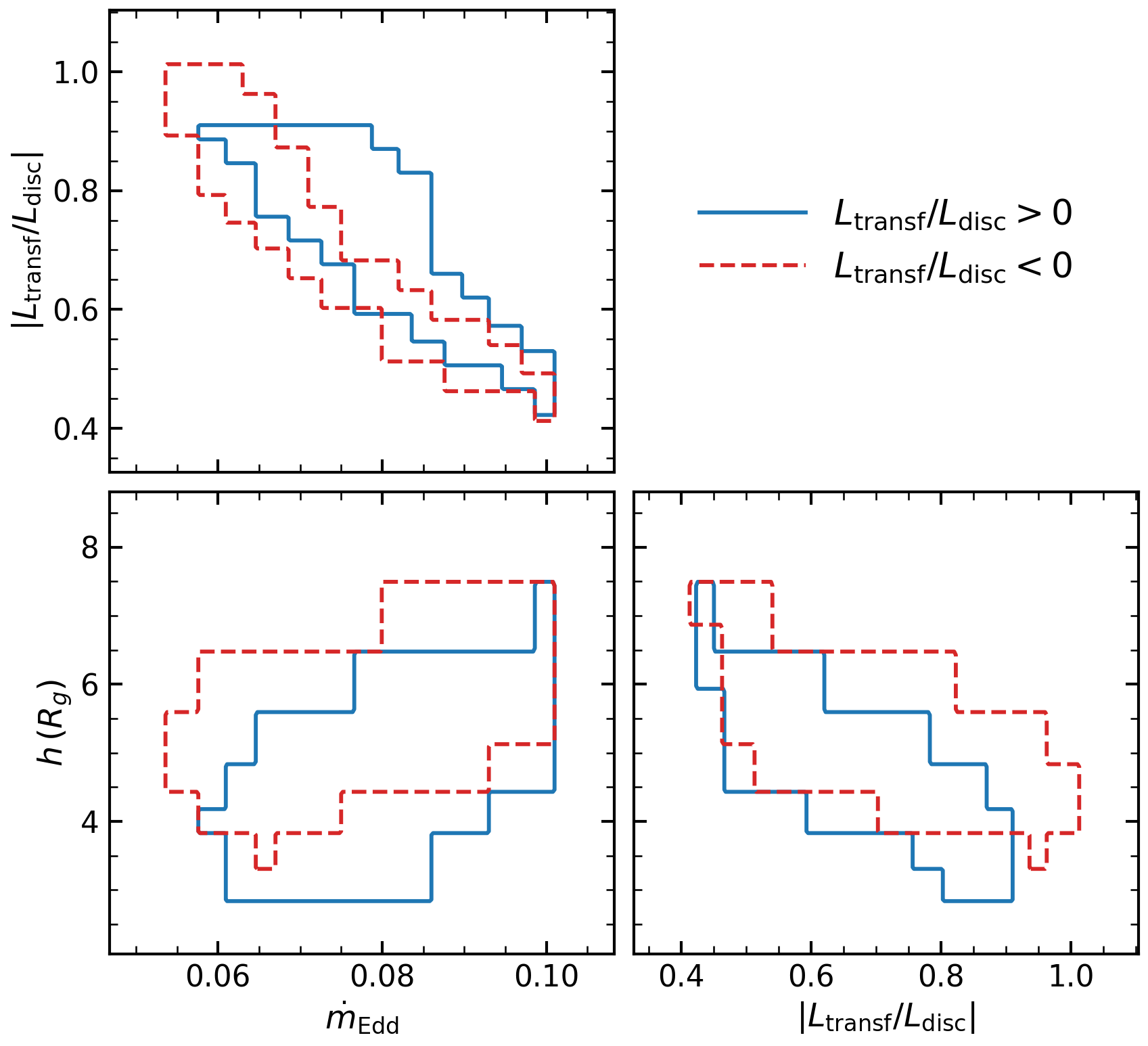}
    \caption{Contour plots of the parameters that fit well both the average SED and the observed UV/optical power spectra (within $1\sigma$), for a corona powered by the accretion disc (\ltransf>0, blue solid line) and by an external source (\ltransf<0, red dashed line).}
    \label{fig:contours}
\end{figure}

For \ltransf>0, the common parameter space spans \medd$\simeq 0.06$--$0.1$, \ltransf$\simeq 0.4$--$0.9$, and $h \simeq 3$--$6\,R_g$, while for \ltransf<0 it spans \medd$\simeq 0.06$--$0.1$, \ltransf$\simeq -1$ to $-0.4$, and $h \simeq 4$--$7\,R_g$. We list these ranges in Table\,\ref{tab:common_parameters}. Figure\,\ref{fig:contours} shows the corresponding contours of the accepted parameter combinations. Because \medd, \ltransf, and $h$ are correlated, the accepted parameters do not fill these ranges but lie within a narrow, inclined region of the parameter space. The figure also shows that the two scenarios for the origin of the coronal power lead to very similar best-fit regions.

Within this common parameter space plotted in Fig.\,\ref{fig:contours}, the best-fitting power spectra yield $\chi^2=46.6$ ($p_{\rm null}\simeq0.07$) for \ltransf>0 and $\chi^2=48.2$ ($p_{\rm null}\simeq0.05$) for \ltransf<0. Figure\,\ref{fig:uvopt_psd} shows the best-fitting model power spectra for the \ltransf<0 case. The best-fitting models for the \ltransf>0 case are almost identical. The best-fitting SED models within the same space give $\chi^2=79.5$ ($p_{\rm null}\simeq0.05$) for \ltransf>0 and $\chi^2=80.7$ ($p_{\rm null}\simeq0.04$) for \ltransf<0, and are very similar to the best-fitting model shown in Fig.\,\ref{fig:mean_sed}. These $\chi^2$ values are also listed in Table\,\ref{tab:common_parameters}. We therefore conclude that the model can reproduce the UV/optical power spectra and the average SED simultaneously, with the same physical parameters. Combining the timing and the spectral information constrains the system considerably more tightly than either dataset on its own.

The Poisson noise levels of the best-fit model power spectra plotted in Fig.\,\ref{fig:uvopt_psd} are $\log C_{\rm PN,\lambda} = -31.01$, $-31.27$, $-30.76$, $-30.86$, $-31.09$, and $-31.09$ for the W2, M2, W1, U, B, and V bands, respectively. The corresponding levels derived from the light curve uncertainties are higher, at $-30.42$, $-30.55$, $-30.43$, $-30.64$, $-30.84$, and $-30.69$. The difference is $\sim$0.2--0.4\,dex in the W1, U, B, and V bands and $\sim$0.6--0.7\,dex in the W2 and M2 bands, which suggests that the light curve errors are overestimated. The power spectra shown in Fig.\,\ref{fig:uvopt_psd} support this, since they show no sign of flattening at the noise levels implied by the light curve errors.

\section{The time lags}
\label{sec:timelags}

\begin{figure}[]
    \centering
    \includegraphics[width=1\linewidth]{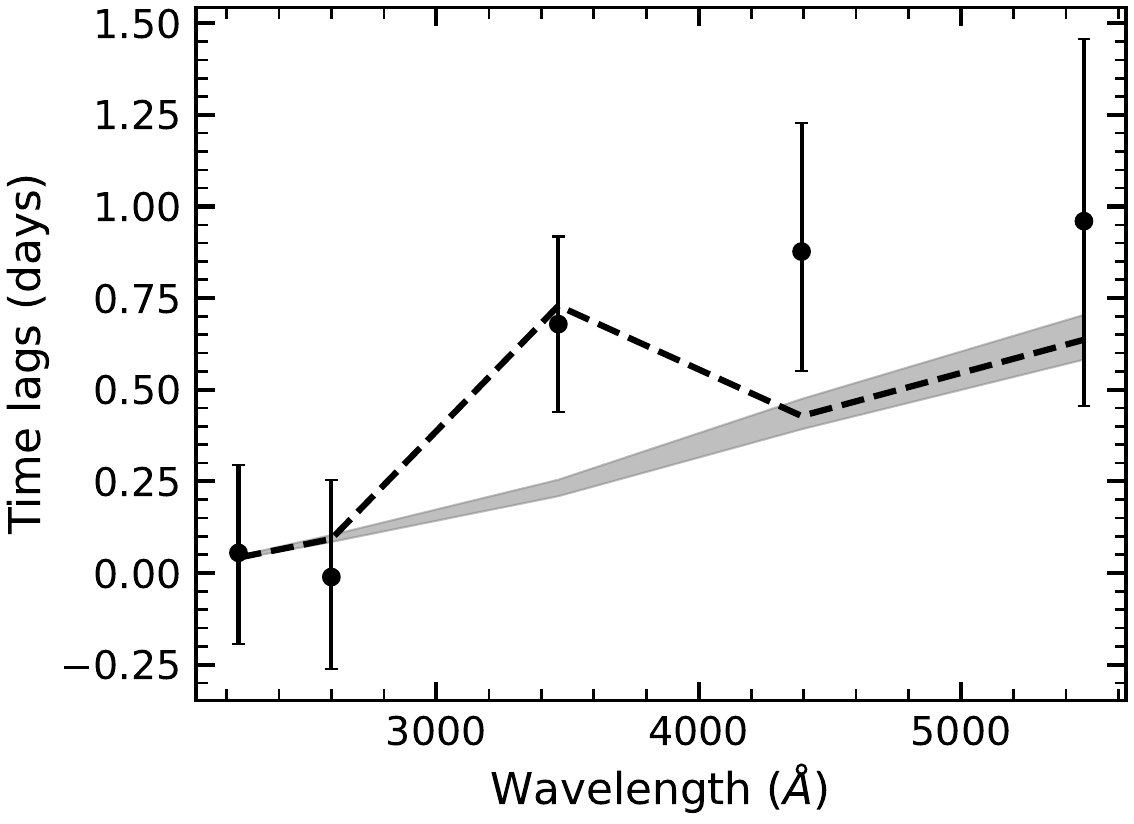}
    \caption{Black points show the observed time lags with respect to the W2 band as computed in \cite{Edelson19}. The grey shaded area shows the region that the model time lags cover in the case of X-ray reverberation for \ltransf<0 and \fcol= 1.7,  
    considering the model parameters that are consistent with the mean SED and the UV/optical PSDs (as explained in Sect.\,\ref{sec:psd_results}). The black dashed line shows the median model time lag when we add the expected contribution from the broad line region in the U band (see Sect.\,\ref{sec:timelags} for details).}
    \label{fig:timelags}
\end{figure}

Here, we test whether models that fit well the average broadband SED and the UV/optical PSDs can also explain the observed UV/optical time lags. Figure\,\ref{fig:timelags} shows the time lags as computed in \cite{Edelson19} using the Interpolated Cross-Correlation Function method \citep{GP87}. In the case of X-ray reverberation, the interband time lags estimated from cross-correlation analysis of the observed light curves are thought to be representative of the centroid of the disc response function \citep[see e.g.][]{Kammoun211}, that is
\begin{equation}
    \label{time lags}
    \tau(\lambda)= \frac{ \int {t\cdot \Psi(\lambda, t) dt}}{\int \Psi(\lambda, t) dt},
\end{equation}
where $\tau(\lambda)$ is the time lag between the X-rays and the light curve at wavelength $\lambda$. We use the discrete form of the above equation and compute the predicted time lags for all parameter combinations in the common parameter space (Table\,\ref{tab:common_parameters}). Since the observed time lags are measured with respect to the W2 light curve, we subtracted the model time lags for the W2 band from the M2, W1, U, B, and V time lags. The shaded area in  Fig.\,\ref{fig:timelags} shows the model time lags for the case of \ltransf<0 (the results for the case of \ltransf>0 are similar). The predicted time lags are consistent with the observations within the errors. The resulting $\chi^2$ values range from 5 to 6.6 (which correspond to $p_{\rm null}$ values ranging from 0.42 to 0.25 for 5 degrees of freedom). We note that we use the time lags as a consistency test of the model and not to derive parameter constraints.

Diffuse emission from gas in the broad line region may also contribute to the observed time lags. An approximate estimate of this contribution in the U band can be made using $\tau_U = 17 \times L^{1/2}_{5100, 44} \times (L_{\rm diff}/L_{\rm total})$ days following equations (4) and (5) of \cite{Netzer22}. Here, $L_{5100, 44}$ is the monochromatic luminosity at 5100\AA, in units of $10^{44}$erg/s, and $L_{\rm diff}/L_{\rm total}$ represents the fraction of diffuse BLR emission relative to the total luminosity at the given wavelength. We find $L_{5100, 44}\simeq0.05$ using the best-fit \texttt{KYNSED} model (Sect.\,\ref{sec:sed}). We estimate the fraction $L_{\rm diff}/L_{\rm total}$ from the ratio between the small blue bump template used to fit the average SED (Sect.\,\ref{sec:sed}) and the best-fit (unobscured) U-band flux; we find $L_{\rm diff}/L_{\rm total}= 0.14^{+0.22}_{-0.14}$ (where the errors correspond to the $1\sigma$ uncertainty for $N_{\rm sbb}$ in Table\,\ref{table:sed_best_fits}). This implies a contribution of the BLR to the U-band lag of $\tau_U = 0.5^{+0.9}_{-0.5}$ days. We note that, according to our best-fit modelling presented in Sect.\,\ref{sec:sed}, the contribution of diffuse emission from the BLR to the mean SED is not well defined. We are able to determine only an upper 1$\sigma$ limit to it. For that reason, the calculation of the time lag which could be due to the BLR emission is not well determined either. Nevertheless, adding this contribution to the model time lag improves agreement with the observations (as shown by the black dashed line in Fig.\,\ref{fig:timelags}). 

Diffuse emission from the BLR is also expected to contribute to the other optical bands, although at a lower level (see Fig.\,2 in \citealt{Netzer22}; see also \citealt{WangWu2025} for measurements of diffuse continuum lags in the V band). Including this contribution in the B and V bands could explain the small differences seen in Fig.\,\ref{fig:timelags}.

Regarding the X-ray-to-W2 lag, we note that it is intrinsically more difficult to measure and to interpret than the interband UV/optical lags. This is because under the reverberation hypothesis, the cross-correlation function between the X-rays and the disc emission at a given wavelength is the convolution of the disc response function with the auto-correlation function of the X-ray variability (see e.g. Eq.\,7 in \citealt{Kammoun211} or \citealt{Peterson93, Welsh99}). Only if the X-ray variability were white noise would the auto-correlation function reduce to a delta function, in which case the cross-correlation would recover the response function itself, and we could measure the time lag assuming it is equal to the centroid of the response function. The X-ray power spectrum of AGN is instead of red-noise character, so the auto-correlation is broad, the cross-correlation is a blurred version of the response function, and its peak need not coincide with the response centroid. 
Therefore, the measured X-ray-to-W2 lags could be substantially larger than the reverberation delay expected for the W2-emitting region of the disc. The interband UV/optical lags are less affected, because the same X-ray auto-correlation enters the cross-correlation of every band and largely cancels when the lags are measured relative to a reference band (see e.g. Sect.\,4.1 in \citealt{Kammoun211} or Sect.\,7 in \citealt{polioudakis26}). Consequently, the UV/optical lag spectrum measured with respect to W2 is the more robust test of the model.

\section{Summary and Discussion}
\label{sec:discussion}

We investigated the spectral and timing properties of the active galaxy NGC\,4151 in the context of X-ray reverberation. We used the light curves and the time-lag measurements of \cite{Edelson19}, who presented the results from the intensive $\sim 70$-day \textit{Swift} monitoring campaign of the source in early 2016. We separated the AGN emission from that of the host galaxy by performing a radial profile fitting analysis and estimated the contribution of emission lines in the UVOT filters using HST/STIS observations. We modelled the broadband average SED of the source, the UV/optical power spectra, and the time lags. Our main results are the following:
\begin{enumerate}
    \item X-ray disc illumination can describe well the average SED of NGC\,4151, both in the case where the corona is powered by the accretion process and when the corona is powered externally. The best-fit parameter values are similar in both cases. \\

    \item X-ray reverberation fits the UV/optical power spectra well, both for the externally powered and the accretion-powered corona scenarios. By combining the timing and spectral properties of the source, we can obtain tighter constraints on the physical parameters of the system. \\

    \item The model also reproduces well the UV/optical time lags using the same physical parameters that provide a good fit to the SED and PSDs. Including a possible contribution from the BLR to the observed delays further improves the agreement with the observations. 

\end{enumerate}
The main result of this work is that X-ray illumination of a standard accretion disc that extends to the innermost stable circular orbit can fit the observed average broadband SED, the UV/optical power spectra and the time lags of NGC\,4151. 
Our results indicate that X-rays can drive the observed UV/optical variations in NGC\,4151 on timescales up to $\sim 70$ days.

\subsection{The disc-corona system in NGC\,4151}
\label{subsec:discussion1}

Below, we discuss the implications of our results for the height and radius of the X-ray corona, and for the Eddington ratio and the origin of the coronal power.

\subsubsection{The corona height and radius}
\label{subsubsec:corona}

Our physical modelling suggests that the timing and spectral properties of NGC\,4151 are consistent with the X-ray illumination of a standard accretion disc in the lamp-post geometry. Although SED analysis alone does not place strong constraints on the height of the X-ray source, when we consider the common parameter space that describes well both the SED and the PSDs, we find that the model favours coronae with heights below $\sim 7R_g$ (within $1\sigma$). In \citet{Papoutsis24}, we modelled the variance spectra of NGC\,4151 and showed that both the UV/optical variance and the observed time lags as a function of wavelength are well reproduced for heights around $\sim8-20R_g$ (in the case of externally powered coronae and maximum BH spin). This is close to our results here. Modelling the SED and the PSDs provides tighter constraints on the model parameters than the variance and time lag spectra did on their own. In addition, Fe K$\alpha$ line reverberation measurements in NGC\,4151 indicate that the broad Fe K$\alpha$ emission responds to the corona illumination originating only a few $R_g$ above the accretion disc \citep{Zoghbi12, Cackett14}.

The X-ray illumination of a standard accretion disc in NGC\,4151 is further supported by the results of the X-ray polarimetric analysis of  \citet{Kammoun26}. They studied the \textit{IXPE} observations of NGC\,4151 and found that, despite initial claims, the observed X-ray polarisation is fully consistent with the hypothesis of X-ray illumination of the disc in the case of a compact corona located above the BH when the polarisation of the X-ray reflection component is taken into account. Their results suggest that the height of the X-ray corona should be $<5 (9) R_g$ at the level of 1(3)$\sigma$. This result is consistent with ours.

Although our model assumes a point-like X-ray source, \texttt{KYNSED} also provides an estimate of the corona radius, $R_{\rm c}$. As discussed in Sect.\,\ref{sec:sed}, this estimate is approximate, but a corona radius considerably larger than its height (by a factor of $\sim 2$ or more) would indicate that the lamp-post geometry is inconsistent with the data \citep{Dovciak22}. For the models in the common parameter space, we find average values of $R_{\rm c}/h \sim 1.05$ for \ltransf<0 and $\sim 1.8$ for \ltransf>0, which become $\sim 1$ and $\sim 1.4$, respectively, when we consider models with $h > 5\,R_g$. The corona radius is therefore comparable to its height, although on average somewhat larger, particularly for \ltransf>0. This difference probably arises from some of the simplifying assumptions of the model. First, the X-ray source is treated as point-like. \citet{Dovciak22} showed that the X-ray spectrum of a point-like source is similar to that of a spherical corona computed with the Monte Carlo radiative transfer code MONK \citep{Zhang19}, with normalisations that differ by at most a factor of $\sim 1.45$, corresponding to an uncertainty of $\sim 20\%$ in the corona radius estimate \citep[see Sect.\,5.3 in][]{Dovciak22}. Second, the illumination of the disc in its inner regions can be sensitive to the corona geometry. In particular, \citet{Zhang24} showed that the illumination profile of a disc irradiated by a spherical corona changes in the inner disc (below $\sim5R_g$) as the corona radius increases \citep[see Fig.\,1 in][]{Zhang24}. Since we assume a maximally spinning BH, our model disc extends down to the ISCO, where these differences are largest. Despite these simplifications, the comparable values of $R_{\rm c}$ and $h$ suggest that a compact corona, a few $R_g$ in size and located close to the BH, provides a reasonable description of NGC\,4151.

\subsubsection{The Eddington ratio and the origin of the coronal power}

Our modelling suggests that the accretion rate in NGC\,4151 lies between 0.06 and 0.1 of the Eddington limit. However, the accretion rate parameter in the model is not equal to the observed accretion rate, which is commonly expressed in terms of the Eddington ratio, $\lambda_{\rm Edd} = L_{\rm bol}/L_{\rm Edd}$, where $L_{\rm bol}$ is the bolometric luminosity and $L_{\rm Edd}$ is the Eddington luminosity. Even if $L_{\rm bol}$ is accurately measured, its value depends on the inclination of the disc. \citet{Kammoun25} investigated the relationship between \medd\ and $\lambda_{\rm Edd}$ and provided a phenomenological formula for this conversion, in the case where the corona is powered by the accretion process (see their Appendix A). It turns out that for $\theta=60^\circ$ the difference between \medd\ and $\lambda_{\rm Edd}$ is very small, so when \ltransf>0 we find $\lambda_{\rm Edd}\sim 0.06-0.1$.  However, for the externally powered corona case, this difference is greater. We used \texttt{KYNSED} to compute $\lambda_{\rm Edd}$ for the common parameter space (shown in Fig.\,\ref{fig:contours})
for \ltransf < 0 and obtained values of $\lambda_{\rm Edd}\sim 0.1-0.14$, higher than those of the \ltransf>0 case.

These estimates can be compared with independent measurements of the bolometric luminosity of NGC\,4151. \citet{Koss2022} report $\log L_{\rm bol}=44.2$, derived from the intrinsic 14--150\,keV luminosity of the 70-month averaged \textit{Swift}/BAT spectrum with a bolometric correction factor of 8. For the BH mass adopted in our analysis ($2.3\times10^7\,M_\odot$), this corresponds to $\lambda_{\rm Edd}\sim0.06$. \citet{Vasudevan09} find $\log L_{\rm bol}=44$--44.2, which yields $\lambda_{\rm Edd}\sim0.03$--0.06. These values are consistent with what we find for \ltransf>0, but they are lower by a factor of $\sim$2 or more than those we find for \ltransf<0.

Simultaneous modelling of the mean SED, the PSDs and the time-lag spectra has the potential to discriminate between an accretion-powered corona and the case where the corona is powered by another process. This is because the spectral and timing predictions of the model differ in these two cases. For NGC\,4151, the SED and timing data alone do not constrain the origin of the coronal power. The comparison with independent estimates of the Eddington ratio could favour an accretion-powered corona. On the other hand, the corona radius favours an externally powered corona, since $R_{\rm c}$ is comparable to $h$ for \ltransf<0 but somewhat larger than $h$ for \ltransf>0, as discussed above. The origin of the coronal power in NGC\,4151, as in AGN in general, therefore remains an open question. Placing such a constraint can provide a valuable test of theoretical models describing the origin and variability of the corona. Using physical modelling based on X-ray reverberation, similar to that employed in this work, \cite{polioudakis26} found that the observed UV/optical power spectra of Fairall\,9 favour a scenario in which the X-ray source is powered by a mechanism that is not directly associated with the accretion power. One possible scenario of this kind is the ``aborted jet'' model of \cite{Ghisellini04}.

\subsection{Comparison with past studies}

An alternative physical interpretation of the X-ray/UV relation in NGC\,4151 was proposed by \citet{Mahmoud20}.
They found that direct X-ray illumination of a standard accretion disc produces UV light curves with more rapid variability than the relatively smooth variations observed in the UV data. They suggested that UV emission is instead dominated by reprocessing of X-ray flux on spatial scales comparable to those of the BLR ($\sim$1.5–20 light-days from the central source). Within this framework, no optically thick material is required at smaller radii. They suggested that the standard accretion disc is replaced by an optically thin flow below the inner radius of the BLR. This interpretation is consistent with observations that do not find evidence for strong relativistic broadening of the Fe K$\alpha$ line \citep{Zoghbi19}. However, more recent observations with \textit{XRISM} find significant evidence for relativistic reflection from the innermost accretion disc, which extends to a radius of $\sim 3R_g$ \citep{xrism26}.

The interpretation of the X-ray/UV correlation in AGN is not trivial, even in the case of X-ray reverberation. \cite{Mahmoud20} assumed a constant disc response function when predicting the UV light curve from the observed X-rays. This assumes a static corona whose geometry and physical properties do not change with time. However, this may not be the case for a roughly spherical corona located above the BH on its spin axis. The X-ray luminosity of such a corona depends on its radius, height, temperature, and optical depth \citep[see Eq.\,12 in][]{zhang23}. If the corona were static, the X-rays could vary only through variations in the seed soft-photon flux. This alone cannot explain the observed X-ray variability, because the variability amplitude of the UV light curves in AGN is generally smaller than that of the X-ray light curves. It is possible, therefore, that the corona is dynamic, with parameters that change over time.

\cite{Panagiotou22b} showed that the X-ray/UV correlation will not be strong if the X-ray corona is dynamic. The UV light curve can be much smoother and apparently less correlated with the X-rays in this case. Reprocessing by a dynamic X-ray corona whose properties, such as height, photon index, and luminosity, evolve over time is probably the case in NGC\,5548 and can explain its weak X-ray/UV correlation \citep{Kammoun24, Papoutsis26}. This is likely the case in NGC\,4151 as well. The X-ray/UV correlation in NGC\,4151 is in fact stronger than in NGC\,5548, with ICCF maximum correlation coefficients between the HX and W2 bands of $\sim0.68$ and $\sim0.39$, respectively \citep[Table 3 in][]{Edelson19}. Therefore, if a dynamic corona can account for the X-ray/UV correlation in NGC\,5548, the same scenario could probably also account for the stronger correlation in NGC\,4151.

We note that \citet{Feng26} found a weaker correlation between the X-ray and UV/optical light curves of NGC\,4151 ($r_{\rm max} \sim 0.1$) in a more recent monitoring campaign. This suggests that the strength of the X-ray/UV correlation in this source varies between campaigns. It would therefore be interesting to model both campaigns with a time-resolved approach, similar to that of \citet{Kammoun24} for NGC\,5548, to test whether X-ray reprocessing can explain the UV/optical variability in both cases, and how the model parameters evolve in each campaign.

\subsection{The driver of the UV/optical variations} 
\label{subsec:discussion2}

We showed that X-ray reverberation is capable of driving the observed UV and optical variations on timescales up to $\sim 70$ days. In addition to variations induced by disc reprocessing of the X-ray illumination, it is also possible that the disc may be intrinsically variable. If the disc in NGC\,4151 is similar to a standard Shakura-Sunyaev type, the usual timescales, and in particular the viscous timescale responsible for the variations in the accretion rate, are long. In the case of the much longer Fairall\,9 light curves, X-ray reprocessing was shown to reproduce the observed variability on all sampled timescales, except for the W2 light curve \citep{polioudakis26}. The observed power spectrum of the W2 band, in Fairall\,9, exhibits excess power on the longest sampled timescales, which may indicate the presence of intrinsic variability originating in the inner accretion disc. However, given the duration of the light curves of NGC\,4151 we studied, we cannot probe the frequency range where the intrinsic variability of the accretion disc can become important.

It is also possible that the broad line region contributes to the observed UV/optical variability. We showed that the diffuse emission from the BLR may contribute to the observed time lags in the U band. The time delays introduced by the diffuse continuum emission of the BLR should depend on the width of the BLR response function. However, the contribution of the variable diffuse emission from the BLR to the observed PSD should depend on the amplitude of the response function, which is not well modelled. We estimate that the diffuse BLR emission contributes only about 15\% of the total U-band flux, so it would need to be highly variable to contribute significantly to the PSD amplitude. Moreover, the U-band PSD in Fig.\,\ref{fig:uvopt_psd} shows no strong positive residuals that would point to an additional source of variability beyond X-ray reprocessing in the disc.

Reprocessing of the variable X-ray emission by a standard accretion disc can successfully reproduce both the spectral and timing properties observed in at least a few sources (namely NGC\,4151, Fairall\,9, NGC\,5548, and NGC\,6814). Extending these detailed spectral and timing studies to a larger sample of AGN with long duration light curves will be essential for constraining the geometry, energetics, and physical origin of the X-ray emitting region, as well as for determining the range of temporal scales over which X-ray reprocessing dominates the observed UV/optical variability in AGN.

\begin{acknowledgements}
We thank the referee for their useful comments that helped us improve the manuscript. S.H.E. thanks Dr Akhil Krishna for discussions and acknowledges institutional support from the Centre of Excellence in Astronomy and Astrophysics, CHRIST (Deemed to be University), Bangalore, and CSR funding from Mane Kancor Ingredients Pvt. Ltd. This work uses Matplotlib \citep{Hunter07}, NumPy \citep{Harris20}, SciPy \citep{Virtanen20}, and PyXspec \citep{pyxspec}. This research has used the NASA/IPAC Extragalactic Database (NED), which is funded by the National Aeronautics and Space Administration and operated by the California Institute of Technology.
\end{acknowledgements}

%
%

\bibliographystyle{aa}
\bibliography{main}

\begin{appendix}
\section{The host galaxy contribution}
\label{app:host}

\begin{figure}[]
    \centering
     \includegraphics[width=1\linewidth]{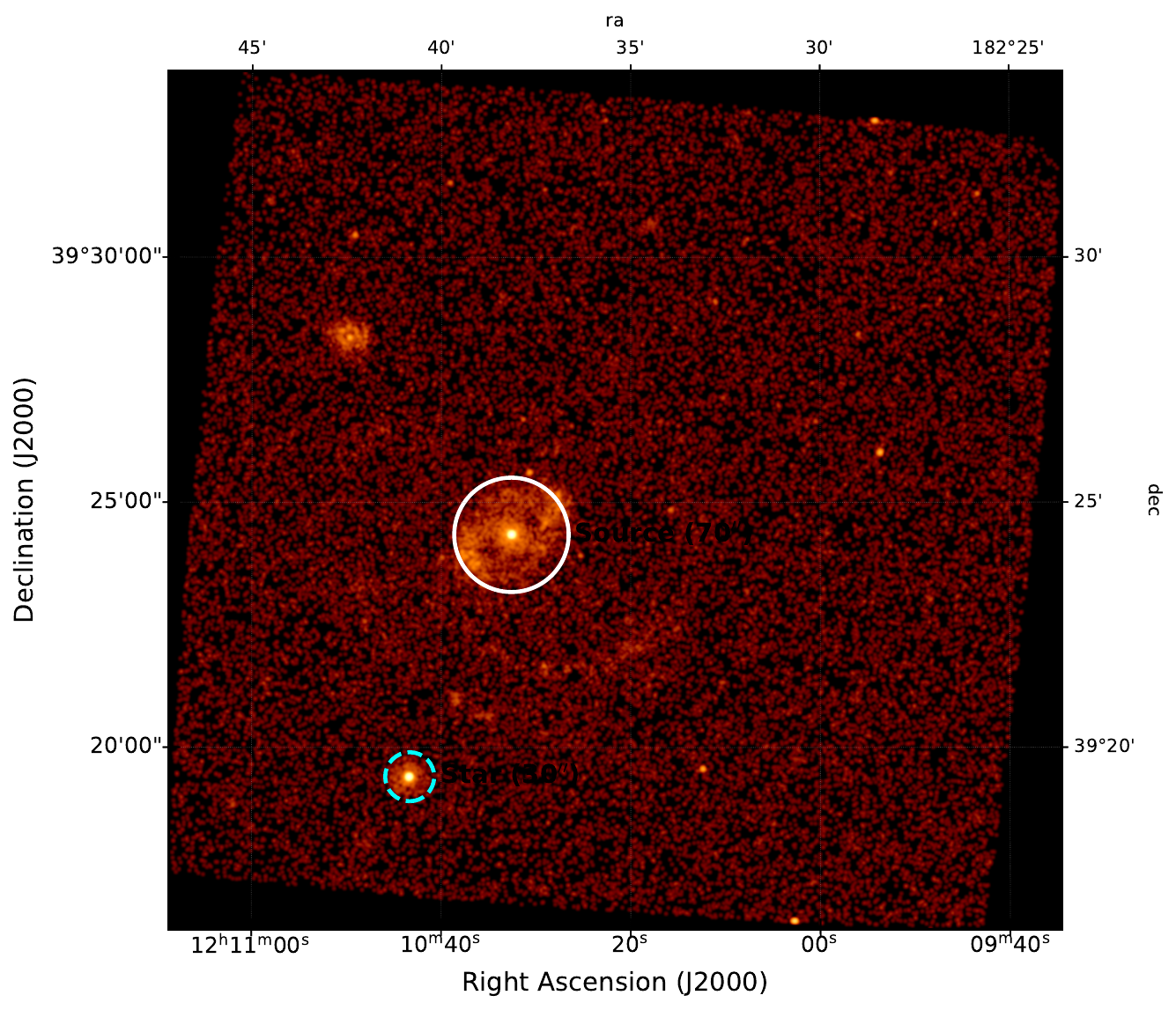}
    \caption{NGC\,4151 observed through the UVOT M2 filter (OBS ID 00034455158). The source extraction regions for the AGN (70\arcsec) and the star (30\arcsec) used for the radial profile analysis are shown with the solid and dashed rings, respectively.}
    \label{fig:M2_image}
\end{figure}

The host galaxy can contribute to the observed UV/optical flux of the broadband filters. To quantify and subtract this contribution from the light curves, we decomposed the radial surface-brightness profile of NGC\,4151 in each UVOT filter using the corresponding sky images. We selected the observation with OBS ID 00034455158 (MJD 57505.69), which corresponds to the observation with the lowest flux during the monitoring campaign and therefore maximises the relative contribution of the host galaxy.

Our goal is to decompose the observed source profile into an unresolved AGN component and an extended host galaxy component. The AGN emission was modelled using the point-spread function (PSF) profile, while the host galaxy was modelled by two exponential surface-brightness profiles. To characterise the PSF empirically, we extracted the radial profile of an isolated field star within a circular aperture of radius 30\arcsec, using \texttt{DS9}, in units of counts/arcsec$^2$. The star and its extraction aperture are shown in Fig.\,\ref{fig:M2_image}. The stellar profile was then fitted with the sum of two Moffat functions plus a constant background component ($C_{\rm bkg}$): 
\begin{equation}
I_{\mathrm{PSF}}(r) =
A_{1}^{\ast}\left(1+\left(\frac{r}{\alpha_{1}}\right)^{2}\right)^{-\beta_{1}}
+
A_{2}^{\ast}\left(1+\left(\frac{r}{\alpha_{2}}\right)^{2}\right)^{-\beta_{2}}
+
C_{\rm bkg}
\end{equation}
where $A_{1}^{\ast}$ and $A_{2}^{\ast}$ are the amplitudes, $\alpha_{1}$ and $\alpha_{2}$ the scale radii, $\beta_{1}$ and $\beta_{2}$ the power-law indices of the two Moffat components. The background level was estimated from multiple source-free regions in the field of view and held fixed during the profile fitting. This procedure was repeated independently for all six filters, and the resulting best-fitting Moffat parameters were used to define the PSF model for each filter. 

\begin{figure}[]
    \centering
     \includegraphics[width=1\linewidth]{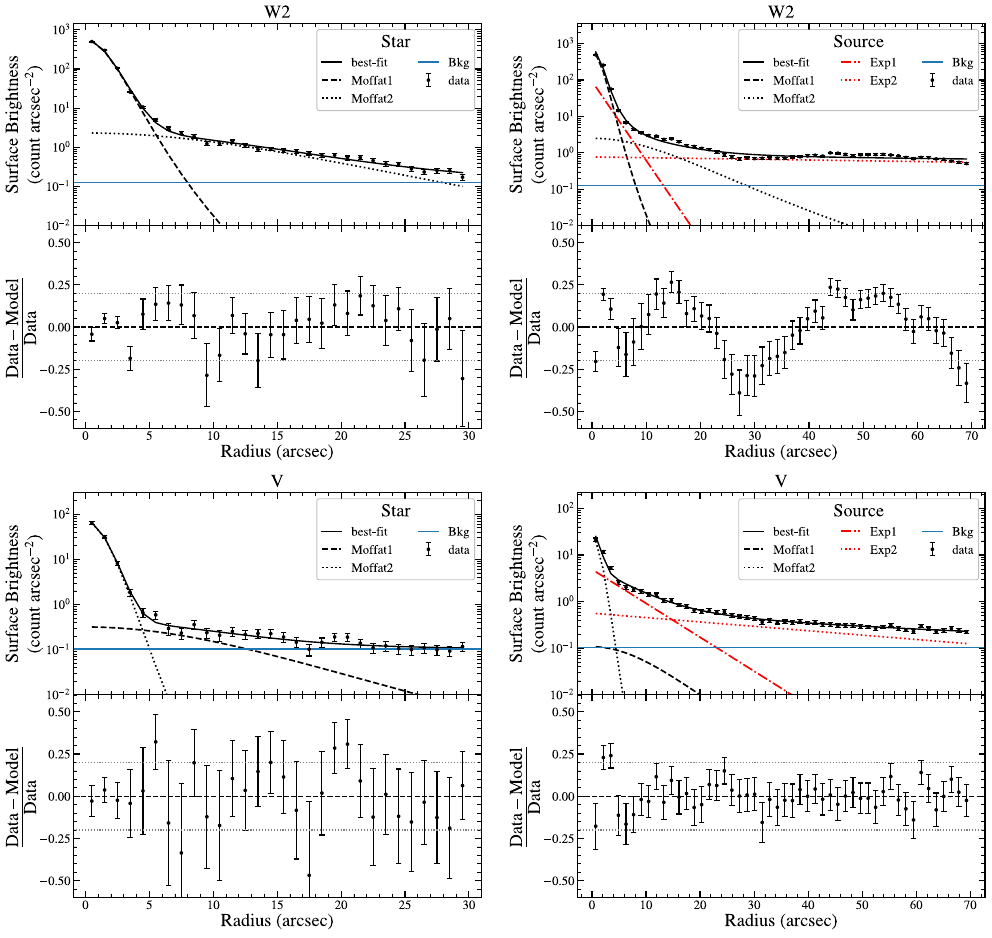}
    \caption{Radial surface brightness profiles of the field star (left panels) and the source (right panels) for the UVOT W2 and V filters. The black solid lines show the best fits to the radial profiles. The black dashed and dotted lines show the two Moffat functions, and the red dotted and dot-dashed lines show the two exponentials used to model the host galaxy. The blue horizontal line shows the background. The bottom panel in each plot shows the best-fit residuals.}
    \label{fig:profile1}
\end{figure}

We then extracted the radial profile of the source from a 70\arcsec\ region (shown in Fig.\,\ref{fig:M2_image}) in the same units as the stellar radial profile. We fitted the profile using the same PSF shape (with the relative amplitudes of the Moffat components fixed to those derived from the reference star) and two exponential profiles describing the host galaxy:
\begin{equation}
I_{\rm host}(r) = A_{e1} \exp\left(-\frac{r}{r_{e1}}\right) + A_{e2} \exp\left(-\frac{r}{r_{e2}}\right)
\end{equation}
plus the same fixed background term $C_{\mathrm{bkg}}$, where, $A_{e1}$ and $A_{e2}$ are the amplitudes and $r_{e1}$ and $r_{e2}$ are the scale lengths of the two exponential components. Figure\,\ref{fig:profile1} shows the radial decomposition that we performed for the W2 and V bands as representative examples. The residuals for the V band are close to zero without any long-range, well-defined structures. In contrast, for the W2 band, we observe strong wavy patterns with an amplitude larger than 20\%. This suggests that the determination of the host galaxy contribution in this band may not be accurate.

We estimated the host galaxy contribution, in units of counts, in each band by integrating the best-fit exponential components out to a radius of 5\arcsec\ (i.e. the aperture used to extract the light curves). To convert this estimate to the units of our light curves (i.e. erg/s/cm$^2$/\AA), we divided by the integral of  $I_{\rm PSF}+I_{\rm host}$ over the same radius and multiplied by the flux of NGC\,4151 in the observation used for the radial profile fitting.

\begin{figure}[]
    \centering
    \includegraphics[width=1\linewidth]{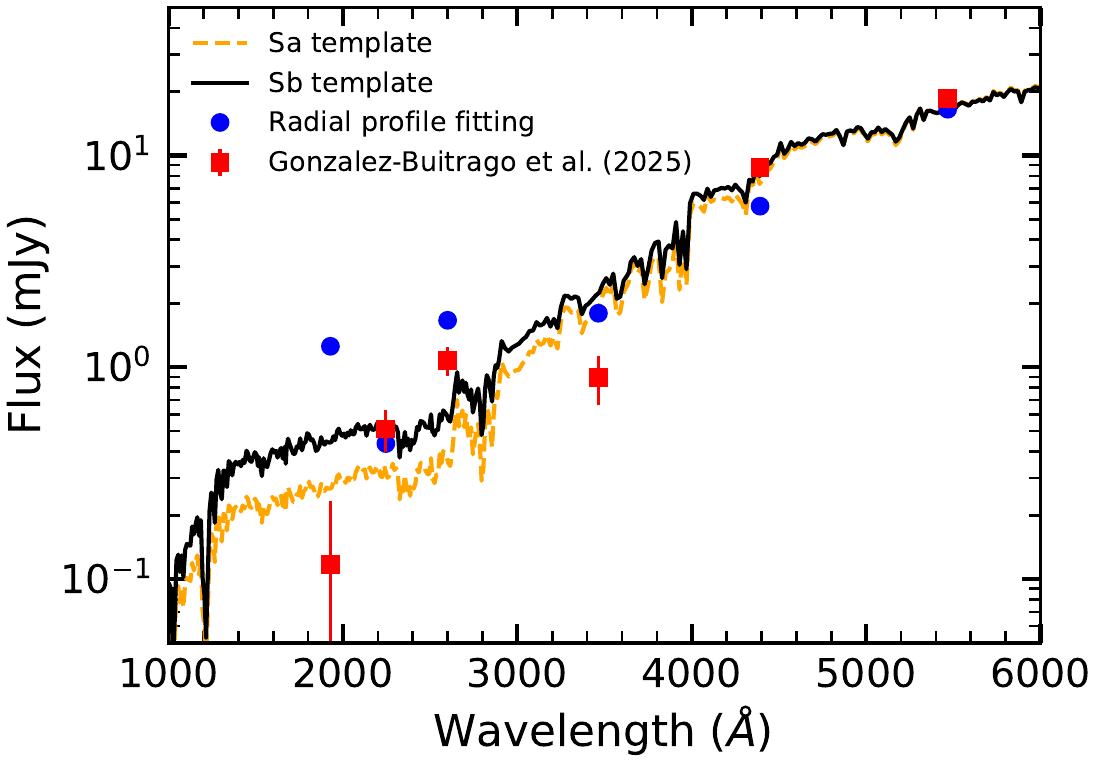}
    \caption{Host galaxy flux computed with radial profile analysis (blue circles). The orange dashed and black solid lines show the flux of an Sa and an Sb galaxy template scaled to the V band flux that we computed. The host galaxy contribution calculated by \cite{Gonzalez-Buitrago25} using flux–flux analysis is shown in red squares. The host galaxy flux that we show is the observed one (i.e. not corrected for Galactic or host galaxy reddening). Since \cite{Gonzalez-Buitrago25} report fluxes corrected for Galactic extinction, we apply a reddening with $E(B-V)=0.0237$ to their measurements in order to enable a direct comparison with our results.}
    \label{fig:host}
\end{figure}

Figure\,\ref{fig:host} shows the computed host galaxy flux (blue points). We also show the host galaxy flux as estimated with the ``flux-flux'' method by \cite{Gonzalez-Buitrago25} (red squares). Our estimates in the M2, B, and V bands are broadly consistent with the flux–flux measurements, but they are higher in the W2, W1, and U bands. NGC\,4151 is classified as a (R')SAB(rs)ab type galaxy (taken from the NASA/IPAC Extragalactic Database). Figure\,\ref{fig:host} shows the Sa and Sb galaxy templates from the Spitzer Wide-Area Infrared Extragalactic (SWIRE) library \citep{Polletta07}, implemented within the \texttt{hostpol} model of \citet{Ezhikode17} and normalised to the V-band flux derived in our analysis. Our host galaxy flux estimates are in good agreement with the templates in the M2, U, B, and V (by construction) bands. However, in the W2 and W1 bands, the measured fluxes are overestimated by a factor of $\sim 3$ (for the Sb template that is closer to our estimates). Given this discrepancy and the partial overlap of the M2 band with W1 and W2, we excluded the W1 and W2 bands from our SED analysis. 

\section{The emission lines contribution}
\label{app:lines}

\begin{figure*}[]
    \centering
    \includegraphics[width=0.8\linewidth]{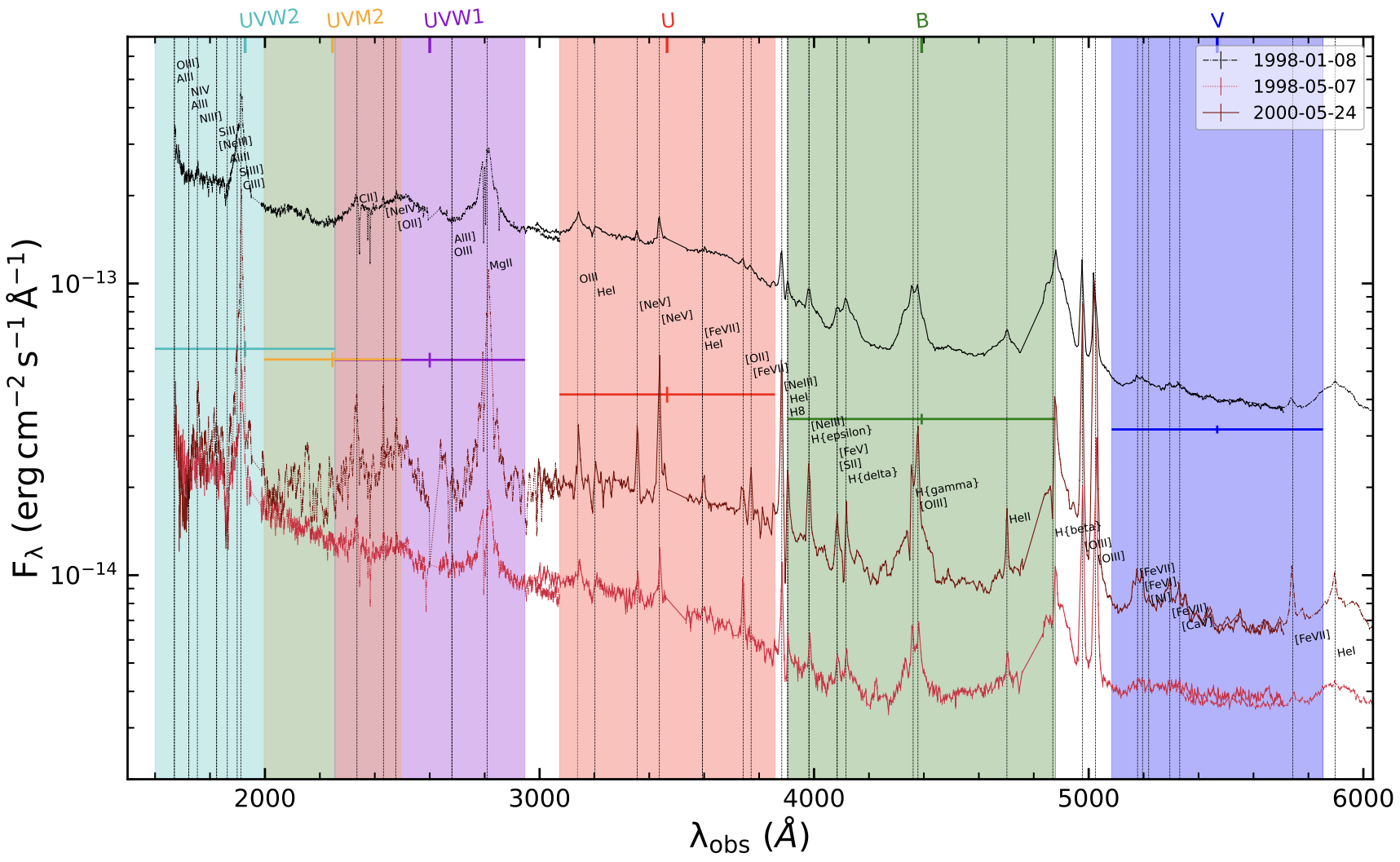}
    \caption{The HST/STIS spectra at three epochs: 1998-01-08 (black line), 1998-05-07 (red line), and 2000-05-24 (brown line). The mean flux values from the UVOT filter light curves are also plotted, along with the FWHM of the filters. Emission lines, along with their identifications, are indicated with vertical dotted lines.}
    \label{fig:hst}
\end{figure*}

Emission lines from the broad and narrow line regions can contribute to the observed flux in the UV/optical filters. To assess the strength of this contribution, we gathered the spectra of NGC\,4151 observed with HST/STIS available at three epochs between 1998 and 2000 (1998-01-08: ID - O42303050, O42303060, O42303070; 1998-05-07: ID - O42305050, O42305060, O42305070; 2000-05-24: ID - O59701010, O59701020, O59701040) from the HST archive\footnote{\url{https://mast.stsci.edu/search/ui/\#/\#/hst}}. The spectral data were acquired using a combination of three first-order gratings, which allowed covering a wide wavelength range, from approximately 1680 to 10,270\AA, with varying spectral resolutions: G230LB (1680-3060\AA, R $\sim$ 700), G430L (2900–5700\AA, R $\sim$ 500), and G750L (5240–10270\AA, R$\sim$500). The spectroscopic observations were conducted using an aperture size of $52\textrm{\arcsec}\times0.1\textrm{\arcsec}$. Figure\,\ref{fig:hst} shows the spectra for each observation along with the full width at half maximum (FWHM) of the UVOT filters. The spectra display numerous broad and narrow emission lines spanning the wavelength ranges covered by the filters. Filters M2 and V are relatively free from emission lines, while the rest of the filters are more affected. For example, the H$\gamma$ and H$\delta$ lines lie within the B band, together with part of the HeII emission line.

To estimate the contribution of emission lines to the total flux measured in each filter, we performed a simple spectral decomposition using \texttt{Sherpa}\footnote{\url{https://cxc.cfa.harvard.edu/sherpa/}}. In particular, we modelled the continuum emission over the 1600–5820 Å range (covering the range from the W2 to the V UVOT filters) with a power-law component representing the AGN continuum. The emission lines were modelled using Gaussian profiles. The host galaxy contribution was described using the same Sb template as in the previous section. Finally, we included a combination of a log-parabolic component and a broad Gaussian profile to account for the small blue bump. We corrected the spectra for the Galactic extinction following \citet{Cardelli89}.

To determine the total flux and the flux of the lines in the UVOT filters, we used the transmission curves from the Spanish Virtual Observatory Filter Profile Service (SVO) database\footnote{\url{https://svo2.cab.inta-csic.es/svo/theory/fps3/index.php?mode=browse&gname=Swift&asttype=}}. We interpolated the transmission curves for the relevant spectral region, multiplied them by the spectra, and integrated to obtain the total flux as follows:
\begin{equation}
F_{\mathrm{tot}} =
\int
T(\lambda)
\left[
f_{\mathrm{PL}}(\lambda)
+
\sum_{i} f_{\mathrm{line},i}(\lambda)
+
f_{\mathrm{host}}(\lambda)
+
f_{\mathrm{SBB}}(\lambda)
\right]
\, d\lambda \,,
\end{equation}
where $T(\lambda)$ is the transmission curve, $f_{\mathrm{PL}}(\lambda)$ is the power-law component, $f_{\mathrm{line},i}(\lambda)$ represents the Gaussians used to model the emission lines, $f_{\mathrm{host}}(\lambda)$ is the host galaxy template, and $f_{\mathrm{SBB}}(\lambda)$ is the component for the small blue bump. To estimate the contribution of the emission lines, we repeated the same calculation considering only the Gaussian components $f_{\mathrm{line},i}(\lambda)$. The ratio of the line flux to the total flux was then used to quantify the fractional contribution of emission lines in each filter. We present these ratios in Table\,\ref{tab:line_contributions}.

We find that emission lines have indeed important and variable contributions to the total flux measured in the photometric bands. The B band appears to be the most affected, with line contributions ranging from about $6$\% to $16$\% between the three observations. The W2 and U bands may be contaminated by $\sim2-8$\%, while for the W1 band, the lines contribute around $\sim2-5$\% to the total flux. In contrast, the M2 and V bands are mostly unaffected by emission lines (line contributions are smaller than $\sim2$\%). However, the M2 band can include contributions from the small blue bump, while the V band is mostly affected by the host galaxy contamination.

This analysis shows that there can be complications when attempting to isolate and model the intrinsic AGN emission from broadband photometric data. We note that the HST/STIS spectra were obtained $\sim$16--18 years before the \swift\ campaign. The values in Table\,\ref{tab:line_contributions} should therefore be regarded as rough estimates of the typical level of line contamination, which may have been different during the campaign. For this reason, we adopted a uniform uncertainty of 5\% for the average SED in the UVOT bands, an indicative level slightly above the mean line contribution over all filters and epochs in Table\,\ref{tab:line_contributions} ($\sim$4\%). In any case, the B band has the largest line contribution, and the best-fit model shows a small positive residual in this band (Fig.\,\ref{fig:mean_sed}), which is not statistically significant.

\begin{table}
\centering
\renewcommand{\arraystretch}{1.2}
\caption{Emission-line contributions for the different UVOT filters at three observing dates.}
\begin{tabular}{ccc}
\hline
Filter & Date & Emission-line \\
 & & contribution (\%) \\
\hline
W2 & 1998-01-08 & 1.8 \\
 & 1998-05-07 & 2.2 \\
 & 2000-05-24 & 7.2 \\
\hline
M2 & 1998-01-08 & 0.3 \\
 & 1998-05-07 & 0.2 \\
 & 2000-05-24 & 0.9 \\
\hline
W1 & 1998-01-08 & 2.4 \\
 & 1998-05-07 & 2.1 \\
 & 2000-05-24 & 5.3 \\
\hline
U & 1998-01-08 & 2.8 \\
 & 1998-05-07 & 4.1 \\
 & 2000-05-24 & 7.8 \\
\hline
B & 1998-01-08 & 7.2 \\
 & 1998-05-07 & 5.6 \\
 & 2000-05-24 & 16.3 \\
\hline
V & 1998-01-08 & 0.4 \\
 & 1998-05-07 & 1.5 \\
 & 2000-05-24 & 0.5 \\
\hline
\end{tabular}
\label{tab:line_contributions}
\end{table}

\section{BAT spectrum uncertainties}
\label{app:bat}
\begin{figure}[]
    \centering
    \includegraphics[width=0.95\linewidth]{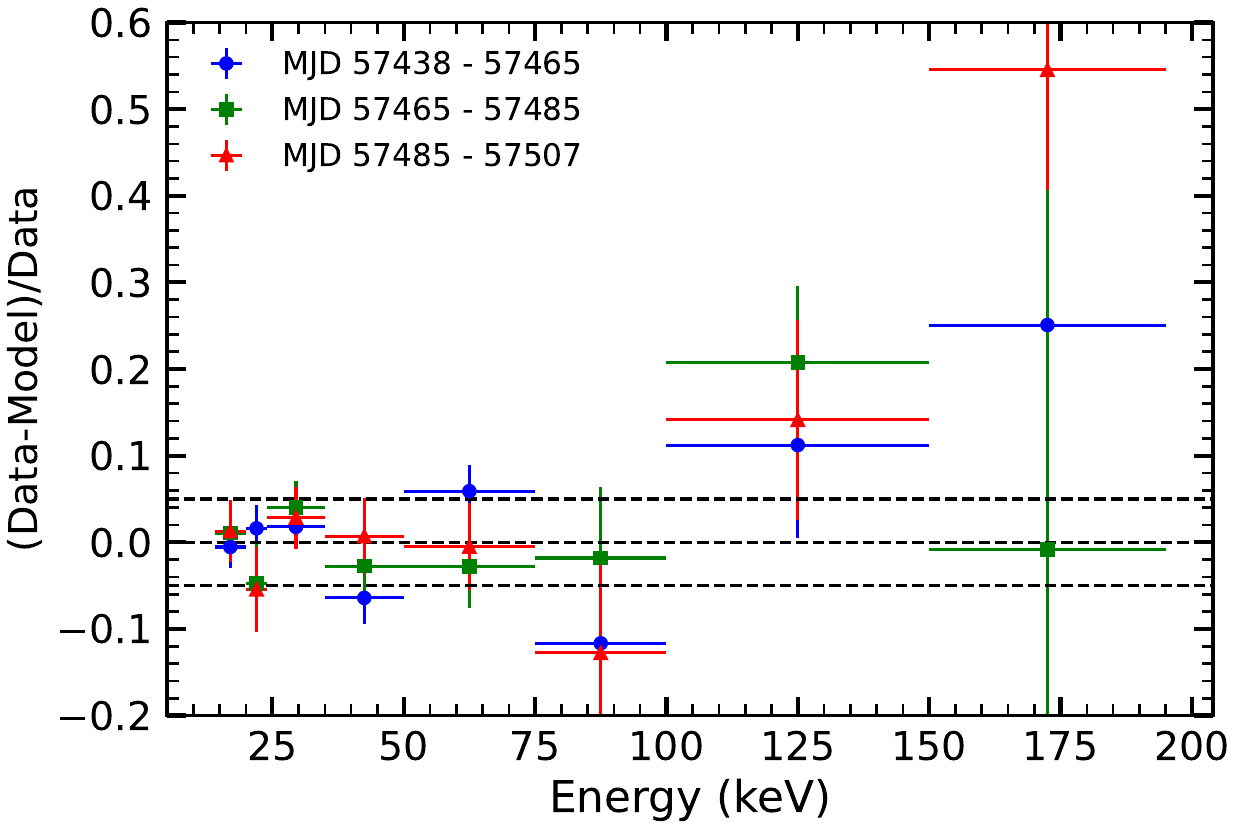}
    \caption{Best-fit residuals for three averaged BAT spectra corresponding to the intervals MJD 57438–57465 (blue circles), MJD 57465–57485 (green squares), and MJD 57485–57507 (red triangles). Dashed horizontal lines indicate residuals of $-0.05, 0$, and $0.05$.}
    \label{fig:bat_ratio}
\end{figure}

To assess the spectral coverage and quality of the BAT data, we constructed three averaged spectra corresponding to three different time intervals: MJD 57438–57465, MJD 57465–57485, and MJD 57485–57507. Each spectrum was fitted independently in \texttt{XSPEC} using both a power-law and a cutoff power-law model, keeping the statistically preferred model in each case. The first interval is better described by a cutoff power law ($\chi^2/\mathrm{dof}=13/5$), whereas the other two are best fitted by a simple power law ($\chi^2/\mathrm{dof}=7/6$ and $8/6$, respectively). The best-fit residuals are shown in Fig.\,\ref{fig:bat_ratio}.

Two main conclusions can be drawn from this analysis. First, at energies $<75$ keV, even when the BAT spectra are fitted independently with a simple phenomenological model, the residuals display a dispersion around zero at the level of $\sim$5\%. In addition, the residuals of different intervals show a similar level of relative scatter with respect to each other. Given the level of this scatter, including a systematic uncertainty of 5\% in the BAT spectra seems appropriate. 

Second, at energies above $\sim$75 keV, the residuals exhibit a significantly increased scatter around zero with respect to the lower energies, indicating that statistical uncertainties and instrumental calibration uncertainties become dominant at these energies. This motivates the exclusion of the last three spectral bins from the analysis.

\end{appendix}
\end{document}